\documentclass[]{aastex701}
\shorttitle{Tomography Reconstructions from Multi-view Coronagraphs}
\shortauthors{Wang et al.}

\received{September 18, 2026}
\revised{December 13, 2026}
\accepted{December 21, 2026}
\usepackage{epsfig}
\usepackage{natbib}
\usepackage{amsmath}
\usepackage{bm} 

\renewcommand{\vec}[1]{{\mathbf #1}}
\newcommand{\deriv}[2]{\frac{{\mathrm d} #1}{{\mathrm d} #2}}

\newcommand{\pder}[2]{\frac{\partial #1}{\partial #2}}

\newcommand{\dl}{~{\mathrm d} l}

\newcommand{\avec}{\vec A}
\newcommand{\rvec}{\vec R}
\newcommand{\mvec}{\vec M}

\newcommand{\dg}{\rm diag}

\newcommand{\rr}{\vec r}
\newcommand{\xx}{\vec x}
\newcommand{\yy}{\vec y}
\newcommand{\sv}{\vec s}

\newcommand\norm[1]{\left\lVert#1\right\rVert}

\begin{document}

\title{Reconstruction of the Global Three-dimensional Coronal Electron Density Using the Log-density Tomography Method with Multiview Coronagraph Observations}


\author[orcid=0000-0003-0053-1146,sname='Wang']{Tongjiang Wang}
\affiliation{Department of Physics, Catholic University of America, 620 Michigan Avenue NE, Washington, DC 20064, USA}
\affiliation{NASA Goddard Space Flight Center, Code 671, Greenbelt, MD 20770, USA}
\email[show]{tongjiang.wang@nasa.gov}

\author[orcid=0000-0001-9498-460X, sname='Jones']{Shaela I. Jones}
\affiliation{Department of Physics, Catholic University of America, 620 Michigan Avenue NE, Washington, DC 20064, USA}
\affiliation{NASA Goddard Space Flight Center, Code 671, Greenbelt, MD 20770, USA}
\email{shaela.i.jonesmecholsky@nasa.gov}

\author[orcid=0000-0001-9326-3448,sname='Arge']{C. Nick Arge}
\affiliation{NASA Goddard Space Flight Center, Code 671, Greenbelt, MD 20770, USA}
\email{charles.n.arge@nasa.gov}

\begin{abstract}
Tomographic reconstructions of the global coronal electron density using white-light coronagraph observations from a single viewpoint have been extensively developed, whereas applications using simultaneous observations from multiple viewpoints remain relatively limited. Here we develop a log-density tomography technique for reconstructing the three-dimensional coronal electron density from single-view and multiview polarized-brightness (pB) observations. The new method avoids unphysical negative-density artifacts and recovers more compact and fine-scale density structures while preserving globally averaged radial density profiles consistent with previous approaches. Applied to coordinated observations from STEREO/COR1-A, COR1-B, and LASCO/C2, the technique enables static multiview tomographic reconstructions of the global corona at a cadence of approximately four days, substantially reducing the data-acquisition interval compared with single-view tomography. The resulting three-dimensional density distributions provide valuable quantitative constraints for evaluating global coronal magnetic and thermodynamic models, demonstrating the potential of multiview tomography for studying the structure and evolution of the global corona.

\end{abstract}

\keywords{\uat{Solar corona}{1483} --- \uat{Solar magnetic fields}{1503} --- \uat{Solar coronal streamers}{1486} --- \uat{Magnetohydrodynamical simulations}{1966} --- \uat{Solar wind}{1534} }

\section{Introduction}
\label{sct:int}
The solar corona is a highly structured, dynamic plasma environment whose three-dimensional (3D) electron density provides important information about the organization and evolution of large-scale coronal structures. White-light coronagraph observations, particularly polarized brightness (pB), provide an important diagnostic of the coronal electron density through Thomson scattering. Because the observed emission is integrated along the line of sight (LOS), however, recovering the 3D coronal density distribution requires tomographic inversion techniques \citep[see][for a summary of the earliest work on this subject]{fra00}. Over the past two decades, tomographic reconstructions of the global corona have been extensively developed using observations from single-view coronagraphs, including SOHO/LASCO, STEREO/COR1 and COR2, and, more recently, Solar Orbiter(SO)/Metis. Both classical rotational tomography, which assumes a quasi-static corona \citep[e.g.,][]{fra02,but05,fra07,fra10,kra09,morg15,morg19,vas24,wan25}, and time-dependent approaches that account for coronal evolution \citep[e.g.,][]{but10,vib16,lamy17,morg21,jaro26}, have been developed to mitigate the effects of the finite data-acquisition interval. These 3D density reconstructions have been used to characterize the 3D geometry of coronal streamers \citep{kra14, alz23}, investigate coronal structure and dynamics \citep{kra11,lamy17, jaro26}, and constrain solar-wind outflows \citep{bunt23,bunt24}. 

The effectiveness of multiview rotational tomography depends strongly on the relative heliocentric longitudes of the observing spacecraft, since their spatial distribution determines the longitudinal coverage provided by simultaneous observations and, consequently, the time required to obtain sufficient rotational sampling. For the configuration involving STEREO-A, STEREO-B, and a near-Earth observer (SOHO/LASCO), the minimum observation period for rotationally sampling a $180^{\circ}$ sweep in Carrington longitude is achieved when the two STEREO spacecraft are each separated from Earth by approximately $60^{\circ}$. In this configuration, the three viewpoints provide complementary longitudinal coverage, allowing the required $180^{\circ}$ rotational sampling to be completed in the shortest time. Other spacecraft configurations generally require a longer observation period to achieve the same longitudinal coverage, thereby reducing the temporal advantage of multiview tomography to varying degrees. Our previous tests have demonstrated the effectiveness of this approach under favorable geometries, with the two STEREO spacecraft separated from Earth by approximately $60^{\circ}$ in November--December 2009 and approximately $120^{\circ}$ in June--July 2012 \citep{wan23a,wan23b}\footnote{\href{https://agu23.ipostersessions.com/default.aspx?s=81-DE-8F-D4-A3-B0-8D-EC-78-21-50-17-AF-36-15-07&guestview=true}{AGU Fall Meeting 2023, iposter SH03-11}}. For both configurations, multiview observations reduced the data-acquisition period from approximately 14 days, as required for conventional single-view rotational tomography, to about 4--5 days.


Despite these advantages, applications of simultaneous multiview coronagraph observations to the 3D tomographic reconstruction of the global corona remain relatively limited. Most previous studies have reconstructed the electron density primarily from observations obtained from a single viewpoint, while observations from other viewpoints have been used mainly for comparison or validation. For example, classical rotational tomography has been applied to total- and polarized-brightness observations from SOHO/LASCO-C2 \citep[e.g.,][]{fra02,fra07,fra10}, pB observations from STEREO/COR1 \citep[e.g.,][]{kra09,wan25}, STEREO/COR2 \citep{morg19,alz23, bunt23}, and from SO/Metis \citep{vas24}. Multiview observations have also been used to validate time-dependent tomographic reconstructions \citep{but10}. In contrast, simultaneous observations from well-separated coronagraph viewpoints offer an important opportunity to shorten the data-acquisition interval substantially, thereby reducing the impact of coronal evolution and improving the temporal sampling of global 3D density reconstructions. The limited use of such observations has been partly due to practical difficulties, including cross-calibration between different instruments and consistent subtraction of the F-coronal background.

Another important limitation of existing tomographic inversions is the occurrence of unphysical negative-density solutions. Such negative values have been attributed to coronal evolution during the data-acquisition interval \citep[e.g.,][]{fra02,fra05,fra07,vas08,but10,vib16}, and/or to genuinely low-density regions, such as coronal holes, where observational uncertainties are relatively large \citep{kra09}. Oscillatory artifacts produced by insufficient smoothness constraints can also introduce negative values, particularly along the longitudinal direction \citep[see also][]{vib16,morg19,wan25}. Previous approaches based on non-negative least-squares (NNLS) algorithms and their variants avoid negative solutions by imposing non-negativity constraints, but negative values are then replaced by zero, producing so-called zero-density artifacts (ZDAs) \citep{fra02,fra07}. Although time-dependent tomography can substantially reduce the occurrence of ZDAs by accounting for coronal evolution, such artifacts are not completely eliminated \citep{vib16}. A method that enforces physical positivity while retaining the ability to recover genuine fine-scale density structures is therefore desirable.

In this Letter, we develop a new tomographic technique that reconstructs the logarithm of the electron density (hereafter referred to as the {\it log-density method}) rather than the electron density itself, from single-view and multiview white-light pB observations. Positivity is enforced through a nonlinear mapping, thereby avoiding the unphysical ZDAs that can arise in conventional linear inversion with non-negative constraints. We first demonstrate that the log-density method avoids the negative-density artifacts and recovers substantially finer density structures than the linear method with radially weighted regularization in our previous study\citep{wan25}. We then apply the technique to coordinated observations from STEREO/COR1-A, COR1-B, and SOHO/LASCO-C2 to reconstruct a sequence of global coronal density distributions for CR 2091. The use of three well-separated viewpoints reduces the data-acquisition interval to approximately four to five days, providing an opportunity to investigate temporal changes in large-scale coronal density structures by comparing successive static 3D reconstructions. Finally, we demonstrate the scientific utility of these reconstructions by using them to assess global coronal magnetic and thermodynamic models. 

\section{Reconstruction Method}
\label{sct:mth}
To reconstruct the 3D coronal electron density from pB measurements, the $i$-th observed pB value, $y_i$, is expressed as the LOS integral,
\begin{equation}
	y_i=\int_{{\rm LOS}_i} K(\rr)N(\rr)\dl,
	\label{eq:pb}
\end{equation}
where $N(\rr)$ is the electron density at position $\rr$, and $K(\rr)$ is the known Thomson-scattering kernel that describes the geometrical dependence of the scattered pB signal \citep[e.g.,][]{vdh50, bill66,que02,wan14}.

We discretize the LOS integral (\ref{eq:pb}) by representing the integrand $K(\rr)N(\rr)$ using trilinear basis functions $B_j(\rr)$,
\begin{equation}
K(\rr)N(\rr)\approx\sum_j \kappa_{ij}\,x_j B_j(\rr),   \label{eq:kn}
\end{equation}
where $x_j$ denotes the electron density at the $j$-th grid point and $\kappa_{ij}$ is the Thomson scattering kernel evaluated at that grid point for the $i$-th LOS. Substituting Equation~(\ref{eq:kn}) into Equation~(\ref{eq:pb}) yields a linear equation for the unknown density vector, $\xx=\{x_1,x_2,...,x_n\}^T$,
\begin{equation}
   y_i = \sum_j a_{ij}\, x_j,   \label{eq:ae}
\end{equation}
where 
\begin{equation}
   a_{ij}=\kappa_{ij}\int_{{\rm LOS}_i}B_j(\rr)\dl 
   \label{eq:aij}
\end{equation}
 are the elements of the forward projection matrix, $\avec$. Collecting all $m$ observed pB values into the data vector, $\yy=\{y_1,y_2,...,y_m\}^T$, the set of linear equations can be written in matrix form as
\begin{equation}
	\avec\xx = \yy.  \label{eq:mod}
\end{equation}
The elements of matrix $\avec$ are calculated by tracing each LOS through the reconstruction grid and evaluating the corresponding Thomson-scattering and basis-function contributions.Essentially identical equations were also presented by \citet{fra00, fra02}.

The linear inverse problem (\ref{eq:mod}) is commonly solved by minimizing the loss function consisting of a data-fidelity term and a regularization term \citep{tik63, fra00, kra09, wan25},
\begin{equation}
	\min_{\mathrm{x}}  F=\norm{\avec\xx-\yy}^2+\mu\norm{\rvec\xx}^2,
	\label{eq:min}
\end{equation}
where the matrix $\rvec$ represents a finite-difference approximation of first- or second-order derivatives, and $\mu$ is the regularization parameter that controls the trade-off between fitting the observations and enforcing solution smoothness. The optimal value of $\mu$ can be determined using cross-validation \citep[e.g.][]{fra02,wan25}. This regularization stabilizes the inversion and suppresses artifacts arising from noise and incomplete data coverage. However, it does not enforce the physical requirement that the electron density remain non-negative.

\citet{wan25} further improved the reconstruction by introducing a radial weighting factor, $w = 1/N_{\rm bg}(r)$ or $1/I_{\rm bg}(r)$ into the regularization term, where $N_{\rm bg}(r)$ and $I_{\rm bg}(r)$ denote the radial profile of the background electron density and background pB, respectively. This weighting weakens the regularization at lower heights, where the coronal density is relatively high, thereby preserving finer coronal structures, while strengthening the regularization at larger heights to suppress oscillatory artifacts and improve the stability of the solution. Nevertheless, radially weighted regularization alone is ineffective in removing unphysical negative density values.

To enforce positivity, we adopt the nonlinear mapping technique introduced by \citet{plow20,plow23}. A related approach was recently presented by \citet{ramos23}, who used a neural field to represent the logarithm of the electron density and fitted the network directly to the coronagraph observations.  In our approach, the electron density vector $\xx$ is expressed as a strictly positive function of a new variable $\sv$ through the exponential mapping,
\begin{equation}
  x_j =e^{s_j}  ~~~~ (j=1,2,\ldots,n).  
\end{equation}
Instead of solving Equation (\ref{eq:min}), we minimize the loss function with respect to the transformed variable $\sv$. For simplicity, the regularization is applied to $\sv$ rather than to the electron density $\xx$: 
\begin{equation}
	\min_{\mathrm{s}}  F=\norm{\avec\xx(\vec{s})-\yy}^2+\mu\norm{\rvec\vec{s}}^2.
	\label{eq:mns}
\end{equation}
Alternatively, regularization can be applied directly to the density vector $\xx(\sv)$, as in \citet{plow23}. In this formulation, radial weighting can also be incorporated into the regularization matrix $\rvec$. We discuss this approach and its implications in Appendix~\ref{sct:aprw}.

  Setting $\pder{F}{\sv}=0$ and applying the chain rule, $\pder{f}{\sv}=\pder{f}{\xx}\cdot\deriv{\xx}{\sv}=\dg(\xx^{\prime}(\sv))\pder{f}{\xx}$, yields a nonlinear equation
\begin{equation}
\dg(\xx^{\prime}(\sv))\avec^T\avec\,\xx(\sv) + \mu\rvec^T\rvec\,\sv = \dg(\xx^{\prime}(\sv))\avec^T\yy,
\label{eq:pfs}
\end{equation}
where $\dg(\xx^{\prime}(\sv))$ denotes the diagonal matrix whose diagonal entries are $\deriv{x_j}{s_j}$ ($j=1,2,\ldots,n$). 

Expanding $\xx(\sv)$ to the first order about a reference value $\sv_0$, $\xx(\sv)\approx\xx(\sv_0)+\dg(\xx^{\prime}(\sv_0))(\sv-\sv_0)$, Equation (\ref{eq:pfs}) can be recast as the following linear system for $\sv$
\begin{equation}
    \mvec\,\sv = \vec{b}, 
    \label{eq:msb}
\end{equation}
where 
\begin{eqnarray}
  \mvec &=& \dg(\xx^{\prime}(\sv_0))\avec^T\avec\,\dg(\xx^{\prime}(\sv_0))+\mu\rvec^T\rvec, \label{eq:dfm} \\  
  \vec{b} &=& \dg(\xx^{\prime}(\sv_0))\avec^T\left[\yy-\avec\left(\xx(\sv_0)-\dg(\xx^{\prime}(\sv_0))\sv_0\right)\right].   \label{eq:dfb}
\end{eqnarray}
Since $\mvec$ is an $n\times{n}$ symmetric positive-definite (SPD) matrix, Equation~(\ref{eq:msb}) has a unique solution, which can be efficiently obtained using the conjugate gradient (CG) method \citep{press93}. The solution provides the update $\Delta\sv=\sv-\sv_0$, from which the new iterate is computed as 
\begin{equation}
    \sv_1=\sv_0+d\Delta\sv,
\end{equation}    
where $d\in(0,1]$ is a damping factor introduced to improve the stability and convergence of the iteration. The resulting Newton--CG algorithm can be summarized as follows:
\begin{enumerate}
    \item Initialization: Choose an initial guess $\sv_0$.
    \item Linearization: Compute $\xx(\sv_0)$ and $\xx^{\prime}(\sv_0)$, and construct the matrix $\mvec(\sv_0)$ and vector $\vec{b}(\sv_0)$.
    \item Linear solve: Solve the linear system $\mvec\sv=\vec{b}$ using the CG method to obtain $\Delta\sv=\sv-\sv_0$.
    \item Update: Compute the next iterate, $\sv_1=\sv_0+d\Delta\sv$, where $d\in(0,1]$.
    \item Iteration: Repeat steps 2--4 until convengence.
\end{enumerate}

In the multiview case, the reconstruction is performed by minimizing the following loss function,
\begin{equation}
	\min_{\mathrm{s}}  F=\sum_{k=1}^N\norm{\avec_k\xx(\vec{s})-\yy_k}^2+\mu\norm{\rvec\vec{s}}^2,
	\label{eq:mvmns}
\end{equation}
where $\avec_k$ and $\yy_k$ represent the forward matrix and the corresponding data vector for the $k$-th vantage point, respectively. By setting $\pder{F}{\sv}=0$ and applying a linear approximation, we obtain a linear system similar to Equation~(\ref{eq:msb}), which can be solved using the same approach. However, in the multiview case,
\begin{eqnarray}
  \mvec &=& \dg(\xx^{\prime}(\sv_0))\left(\sum_{k=1}^N\avec_k^T\avec_k\right)\,\dg(\xx^{\prime}(\sv_0))+\mu\rvec^T\rvec, \label{eq:mvdfm} \\  
  \vec{b} &=& \dg(\xx^{\prime}(\sv_0))\sum_{k=1}^N\avec_k^T\left[\yy_k-\avec_k\left(\xx(\sv_0)-\dg(\xx^{\prime}(\sv_0))\sv_0\right)\right].   \label{eq:mvdfb}
\end{eqnarray}

\section{Observations and Data Preparation}
\label{sct:obs}

In this study, we demonstrate the application of the log-density method through two representative examples. In the first example, the 3D coronal electron density is reconstructed from pB observations acquired from a single vantage point, requiring data collected over approximately half a solar rotation. Specifically, we reconstruct the density distribution for CR 2098 using 28 pB images obtained by STEREO/COR1-B at a 12-hour cadence between 23 June 2010, 17:55 UT, and 7 July 2010, 00:05 UT. This data set was previously used to demonstrate the linear method with radially weighted regularization \citep{wan25}. We also compare the reconstructions obtained using the log-density and linear methods, both with radially weighted regularization (see Appendix~\ref{sct:aprw}). 

In the second example, we demonstrate multi-spacecraft reconstructions of CR 2091, which require only approximately four to five days of observations by combining coordinated pB measurements from STEREO/COR1-A, STEREO/COR1-B, and SOHO/LASCO-C2. During this period, the three spacecraft were nearly optimally separated by approximately $60^{\circ}$ \citep[see][]{sas19}. Using the linear method with radially weighted regularization, \citet{wan25} reconstructed the 3D coronal electron density for CR 2091 from a total of 29 pB images (8 from STEREO/COR1-A, 10 from STEREO/COR1-B, and 11 from LASCO-C2) acquired near the midpoint of the Carrington rotation, between 18 December 2009, 12:00 UT and 23 December 2009, 02:56 UT. In the present study, we apply the log-density method to the same data set to facilitate a direct comparison between the two methods. We further perform eight consecutive 3D electron density reconstructions sampled at approximately four-day intervals to investigate the temporal evolution of the global coronal density structure during CR 2091 (see Section~\ref{ssc:mrc}).

In addition, we perform a series of single-view tomographic reconstructions using STEREO/COR1-A and COR1-B observations, with each reconstruction centered on the same reference times as the corresponding multiview reconstruction. We then compare the two sets of results to assess how the shorter acquisition interval improves the reconstruction and tracking of the temporal evolution of large-scale coronal density structures (see Appendix~\ref{sct:apst}).

The calibrated pB images are processed with a despiking algorithm to remove cosmic-ray hits and hot pixels, and are then rebinned to a $128\times128$ format. The LOS direction corresponding to each pixel is determined by transforming the image coordinates into Carrington coordinates \citep[see][]{fra02,kra06}. We note that the roll-calibration procedure applied to STEREO/COR1 pB observations can introduce a systematic underestimate of the coronal brightness, particularly in coronal holes, where near-zero pB values may result \citep{fra12}. Consequently, the reconstructed electron densities in these regions may be subject to substantial uncertainties. We therefore focus our analysis and interpretation primarily on the streamer structures, where the pB signals are stronger and the signal-to-noise ratios are generally higher.

For density reconstruction using observations from a single STEREO spacecraft, we perform the inversion on a spherical grid of $181\times91\times51$ in the longitudinal, latitudinal, and radial directions within a domain of $1.5 \le r \le 4.0,R_\odot$. This corresponds to a grid spacing of $2^{\circ}$ in both longitude and latitude, and a radial grid spacing of $0.05,R_\odot$. For multi-spacecraft reconstructions using observations from STEREO/COR1-A, COR1-B, and SOHO/LASCO-C2, we adopt a spherical grid of $181\times91\times37$ within a domain of $2.2 \le r \le 4.0,R_\odot$.

\section{Results}
\label{sct:res}
\subsection{Comparison between the Log-Density and Linear-Method Reconstructions}
\label{ssc:cpr}

\begin{figure*}[ht!]
\plotone{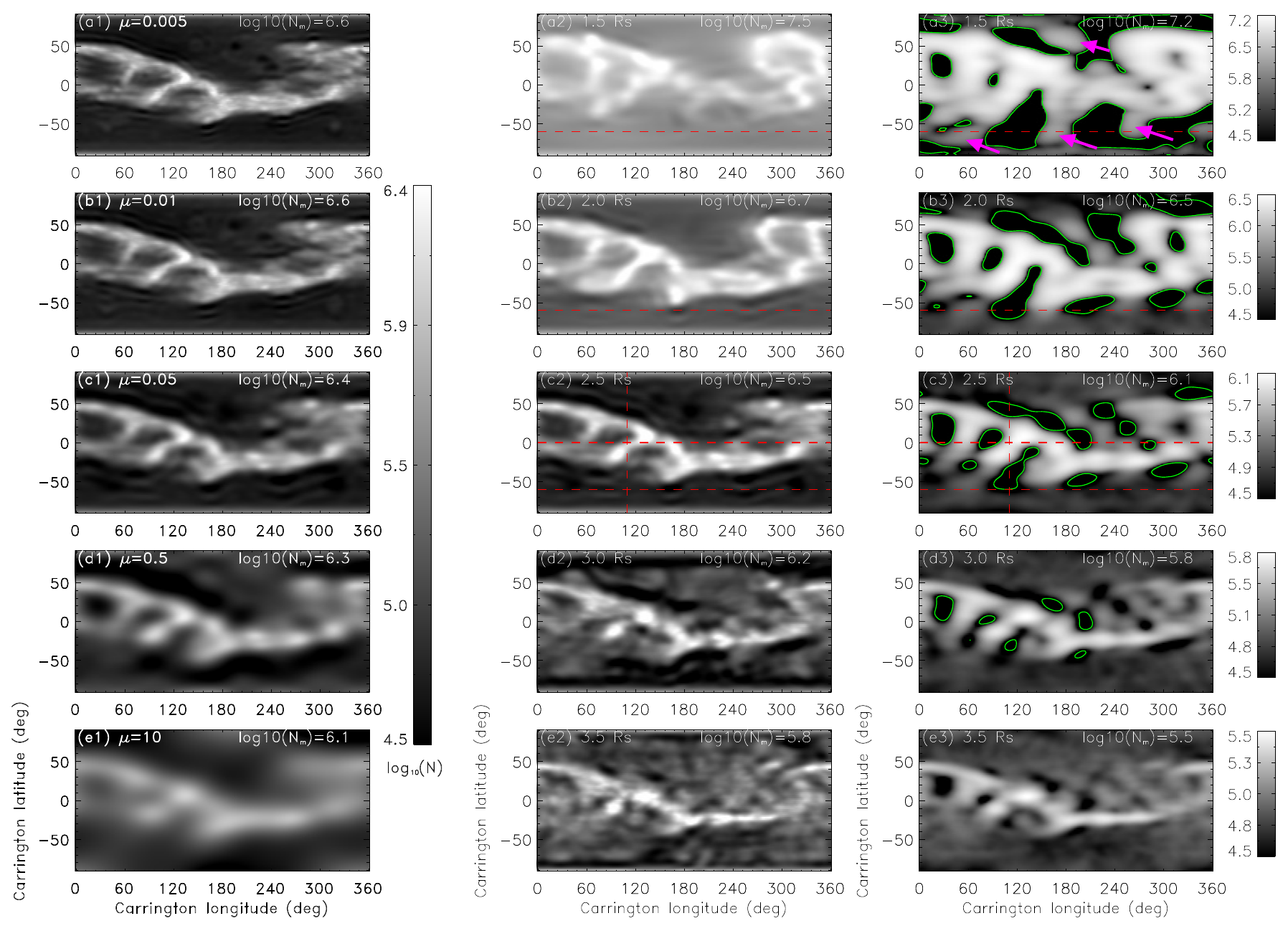}
\caption{ 
Tomographic reconstructions of the 3D coronal electron density for CR 2098 from only STEREO/COR1-B observations. Left panels: Spherical cross-sections of the electron density, shown on a logarithmic scale at a heliocentric distance of 2.5 $R_\odot$, obtained using the log-density method with regularization parameters of (a1) $\mu = 0.005$, (b1) $\mu = 0.01$, (c1) $\mu = 0.05$, (d1) $\mu = 0.5$, and (e1) $\mu = 10$.
Middle panels: Electron density distributions at heliocentric distances of 1.5, 2.0, 2.5, 3.0, and 3.5 $R_\odot$, reconstructed using the log-density method with $\mu_{\rm best} = 0.05$. Right panels: Same as the middle panels, but reconstructed using the linear method with radially weighted regularization and $\mu_{\rm best} = 0.3$. For ease of comparison between the two methods, the density distributions at each height are displayed using the same logarithmic color scale. In the right panels, the contours indicate the regions of nonpositive values. The horizontal and vertical dashed lines in panels (a2)-(c2) and (a3)-(c3) indicate the locations of the cuts used to generate the density profiles shown in Figure 2. In panel (a3), the purple arrows highlight structures that are likely reconstruction artifacts.
\label{fig:pcmap}}
\end{figure*}

\begin{figure*}[ht!]
\plotone{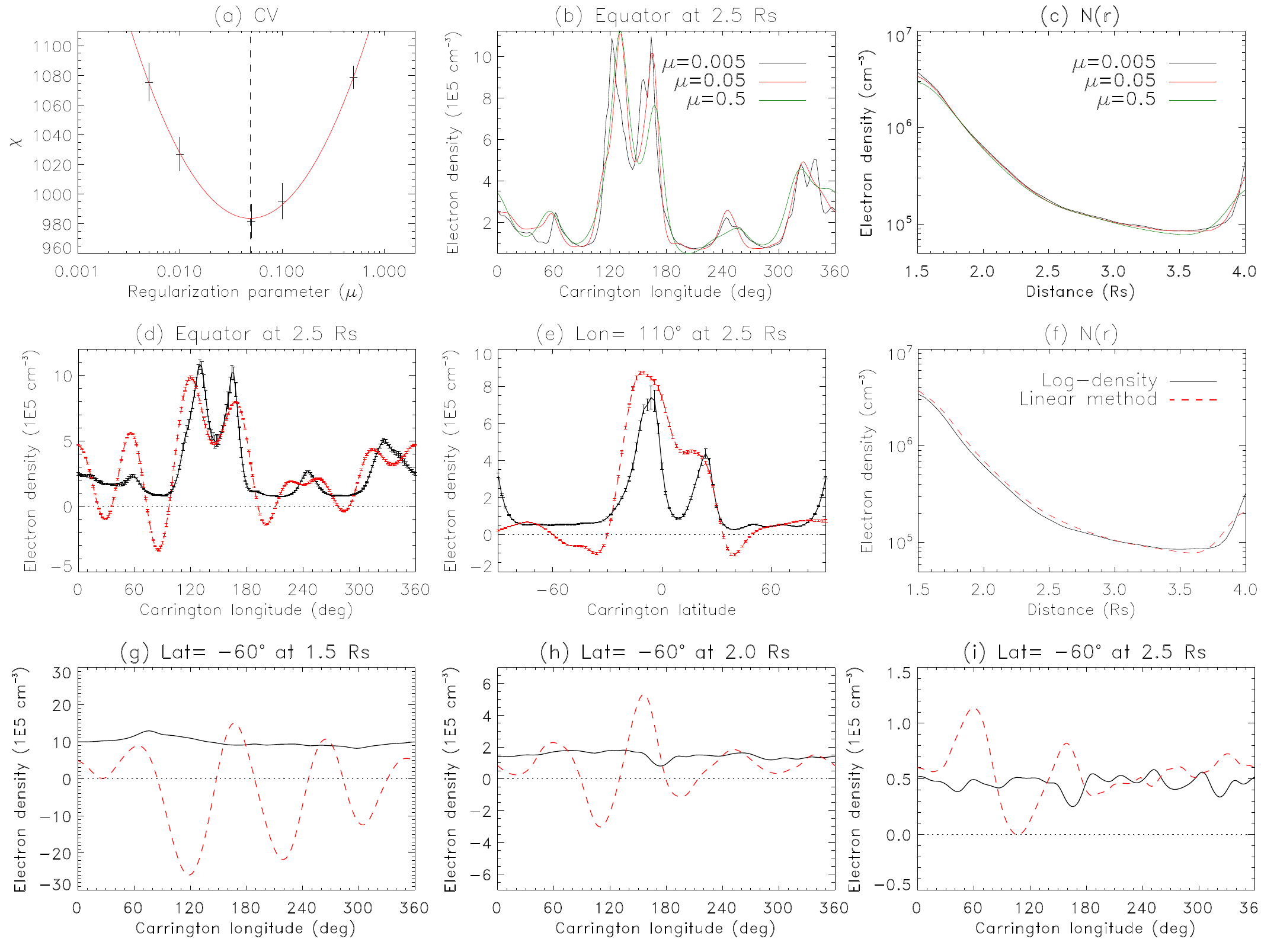}
\caption{(a) Determination of the optimal regularization parameter by fitting a parabola to the $\chi$ values of the solutions reconstructed using the log-density method for different $\mu$ values. The vertical dashed line marks the optimal value, $\mu_{\rm best} = 0.0049$.  (b) Density profiles along the equator at 2.5 $R_\odot$, and (c) radial profiles of the globally averaged density for the cases with $\mu = 0.005$, 0.05, and 0.5, respectively. Comparisons between the log-density reconstruction with $\mu = 0.05$ (black solid line) and the linear-method reconstruction with radially weighted regularization and $\mu = 0.3$ (red dashed line): (d) density profiles along the equator at 2.5 $R_\odot$, (e) density profiles along a latitudinal cut at longitude $110^\circ$ at 2.5 $R_\odot$, (f) radial profiles of the globally averaged density, and (g)--(i): Density profiles along a longitudinal cut at latitude $-60^\circ$ at 1.5, 2.0, and 2.5 $R_\odot$, respectively. Note that in (f), for the linear-method reconstruction, the radial density profile is calculated by averaging only the positive values.
\label{fig:pcprf}}
\end{figure*}

We first present the results of the 3D electron density reconstruction for CR 2098 using pB observations from STEREO/COR1-B. Figures~\ref{fig:pcmap}(a1)–(e1) show the density distributions reconstructed in a spherical coordinate system using the log-density method with different values of the regularization parameter, $\mu$. We adopt a second-order smoothness constraint, implemented through a second-order centered-difference approximation \citep[see][for details]{wan25}, and apply it to the variable $\sv$ in the mapping function.

The results show that the smallest regularization parameter ($\mu = 0.005$) produces the solution with the finest spatial structures; however, it is also more susceptible to overfitting the data noise (panel a1). In contrast, an excessively large value of $\mu$ (e.g., $\mu = 10$, shown in panel e1) leads to clear underfitting, or equivalently, excessive smoothing of the reconstructed density distribution. Figure~\ref{fig:pcprf}(b) compares the density profiles along the equator at a heliocentric distance of 2.5 $R_\odot$ for $\mu = 0.005$, 0.05, and 0.5, while Figure~\ref{fig:pcprf}(c) presents the corresponding globally averaged density profiles as a function of radial distance.

We use the $n$-fold cross-validation (CV) approach proposed by \citet{wan25} to determine the optimal value ($\mu_{\rm best}$) of the regularization parameter. Figure~\ref{fig:pcprf}(a) shows the determination of $\mu_{\rm best}$ by fitting the dependence of $\chi$ on $\mu$ in logarithmic space with a parabolic function and locating its minimum. For each value of $\mu$, the mean $\chi$ and its uncertainty were calculated from the average and standard deviation of five CV realizations. In each realization, 20\% of the data were randomly selected as the validation set for calculating $\chi$, while the remaining 80\% were used for the inversion. This procedure yields $\mu_{\rm best}=0.049$.

Figures~\ref{fig:pcmap}(a2)–(e2) display spherical cross-sections of the reconstructed electron density at different heliocentric distances for the case of $\mu=0.05$. For comparison, Figures~\ref{fig:pcmap}(a3)–(e3) show the corresponding density distributions reconstructed from the same data set using the linear method with radially weighted regularization, the same grid, $\mu_{\rm best}=0.3$, and a radial weighting factor of $w = 1/N_{\rm bg}(r)$. The comparison demonstrates that the log-density method, by enforcing positivity through a nonlinear mapping, avoids the unphysical negative-density values that can arise in the linear-method reconstruction with radially weighted regularization. It also better preserves fine-scale density structures. Nevertheless, some low-density regions in the log-density reconstruction spatially coincide with the ZDAs in the linear-method reconstruction and may still reflect reconstruction artifacts associated with temporal evolution of the corona during the observation interval.

Figures~\ref{fig:pcprf}(d) and (e) compare the density profiles  obtained from the log-density and linear-method reconstructions at 2.5 $R_\odot$, along the equator and along a latitudinal cut at longitude $110^{\circ}$, respectively. The comparison shows that the density structures reconstructed with the log-density method are significantly narrower in both the latitudinal and longitudinal directions than those obtained with the linear method with radially weighted regularization, while their peak densities remain comparable. Figure~\ref{fig:pcprf}(f) further shows that the radial profiles of the globally averaged density are in good agreement between the two methods.

Note that the error bars of the density profiles shown in panels (d) and (e) represent the standard deviations of the mean densities calculated from the five CV realizations. For data points between longitudes $100^{\circ}$ and $190^{\circ}$ (see panel (d)), the average relative errors for the log-density method are estimated to be 2.5\%, 3.3\%, 5.6\%, 6.5\%, and 6.5\% at 1.5, 2.0, 2.5, 3.0, and 3.5 $R_{\odot}$, respectively. The corresponding relative errors for the linear method with radially weighted regularization are 3.3\%, 3.3\%, 1.9\%, 1.4\%, and 1.7\%, respectively. The uncertainty of the reconstructed densities obtained with the log-density method is therefore slightly larger at greater heliocentric distances.

We identify several artificial density structures (e.g., those indicated by the arrows in Figure~\ref{fig:pcmap}(a3)) in the linear-method reconstruction by comparing it with the log-density reconstruction. Figures~\ref{fig:pcprf}(g)–(i) show density profiles along a longitudinal cut at latitude $-60^{\circ}$ crossing these structures at heliocentric distances of 1.5, 2.0, and 2.5 $R_\odot$, respectively. The oscillatory behavior of the density profiles derived from the linear-method reconstruction suggests that these features are likely artifacts arising from inversion instability in the presence of data noise. Such instability may also contribute to the occurrence of negative density values in the reconstructed solution \citep{wan25}. In contrast, the corresponding profiles obtained from the log-density reconstruction are either nearly flat or exhibit only small-amplitude fluctuations.

We also note the presence of density enhancements near both the northern and southern polar regions at various heliocentric distances in the log-density reconstruction (see Figures~\ref{fig:pcmap}(a2)–(e2) and Figure~\ref{fig:pcprf}(e)). These features may be artifacts associated with the positivity constraint, although their origin is not yet understood. Notably, similar enhancements are absent from the linear-method reconstruction with radially weighted regularization.

In addition, Appendix~\ref{sct:apdd} summarizes the databases of 3D electron density reconstructions obtained from STEREO/COR1-A and COR1-B pB observations using both the linear method with radially weighted regularization and the log-density method. These databases cover CRs 2052--2154, spanning the period from 2007 January to 2014 September.

Appendix~\ref{sct:aprw} presents a comparison of the CR 2098 density reconstructions obtained using the log-density and linear methods, both with radially weighted regularization. We find that the log-density method better preserves fine-scale density structures and effectively reduces the oscillatory artifacts present in the linear-method reconstruction. The log-density reconstructions obtained with and without radial weighting, each using its respective optimal regularization parameter, exhibit only subtle differences. This may be because the smoothness regularization based on derivatives of the logarithmic density implicitly incorporates a density-dependent normalization.

\subsection{Multiview Density Reconstructions}
\label{ssc:mrc}

\begin{figure*}[ht!]
\begin{interactive}{animation}{mov_fig3.mp4}
\plotone{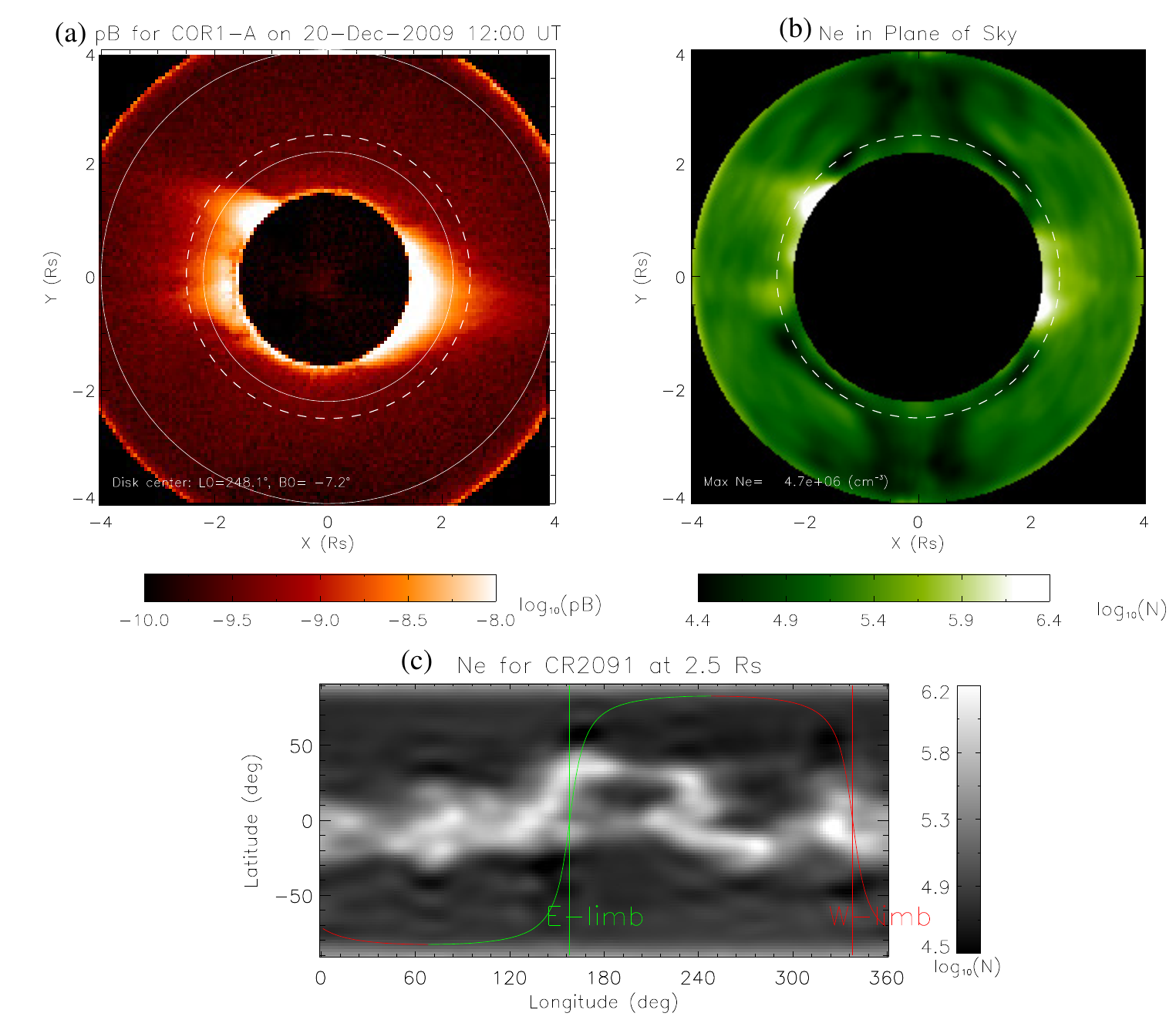}
\end{interactive}
\caption{ Reconstructions of the 3D electron density for CR 2091 using observations from STEREO/COR1-A, COR1-B, and SOHO/LASCO-C2 acquired during the period near the midpoint of the Carrington rotation (18–23 December 2009). (a) Polarized-brightness (pB) image observed by COR1-A. The two solid circles mark the inner (2.2 $R_\odot$) and outer (4.0 $R_\odot$) boundaries of the region from which the input data are sampled. The dashed circle denotes a heliocentric distance of 2.5 $R_\odot$. (b) Cross-section of the reconstructed 3D electron density in the plane of the sky (POS) corresponding to the viewing geometry of the COR1-A observation shown in panel (a). (c) Spherical cross-section of the reconstructed 3D electron density at a heliocentric distance of 2.5 $R_\odot$. The green and red curves indicate the locations of the east and west limbs, respectively, in Carrington coordinates corresponding to the pB image shown in panel (a). The green and red vertical lines mark the corresponding limb positions obtained when the solar axial tilt is neglected. An animation corresponding to this figure presents 29 pB images used for the 3D density reconstruction (panel (a)) covering the period from 12:00 UT on 2009 December 18 to 03:00 UT on 2009 December 23, the corresponding density cross-section in POS (panel (b)), and the corresponding limb locations (panel (c)). The real-time duration of the animation is 6 s.
\label{fig:mvwc}}
\end{figure*}

\begin{figure*}[ht!]
\plotone{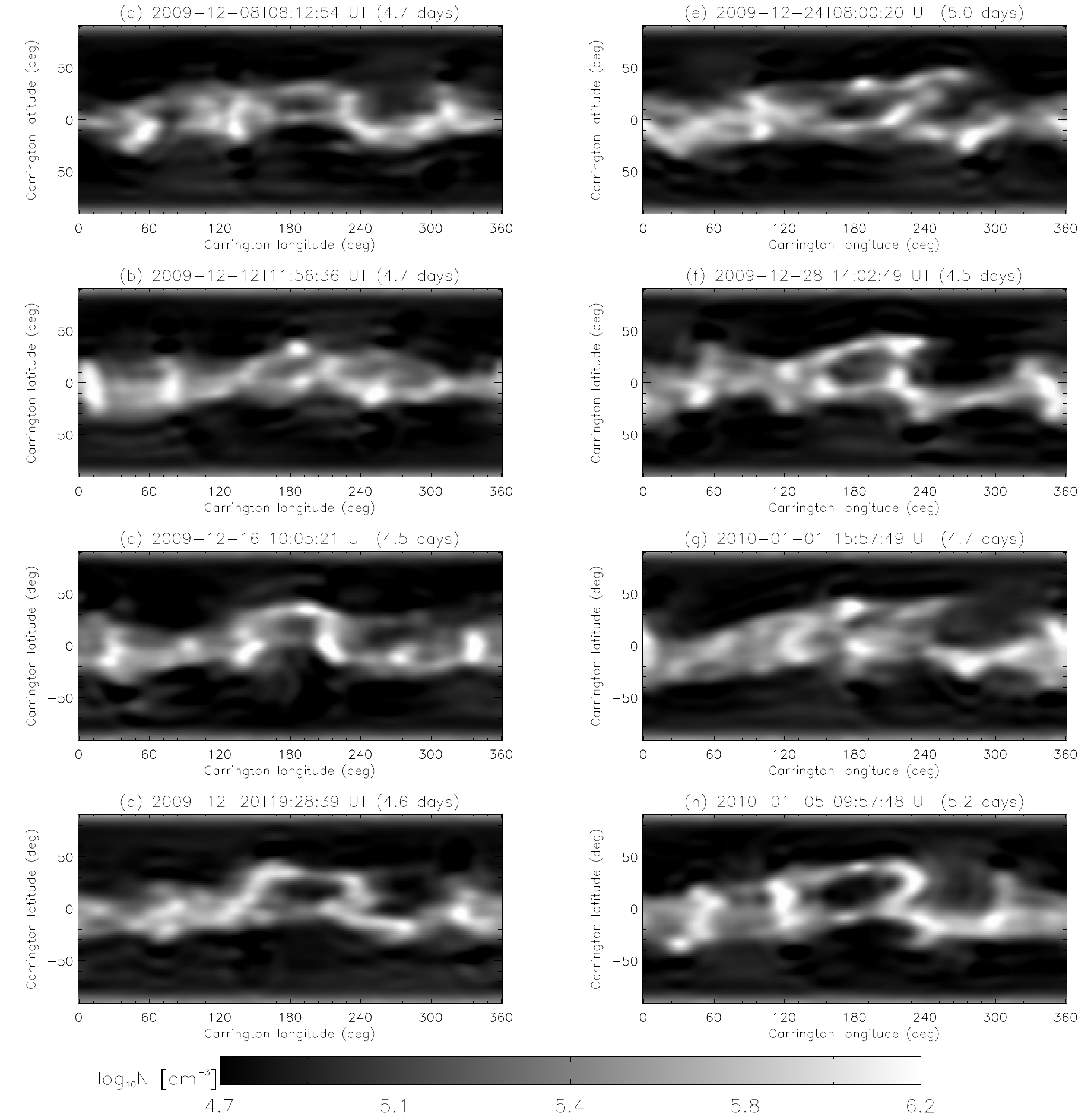}
\caption{Eight 3D electron densitiy reconstructions, sampled at approximately four-day intervals from multiview observations by STEREO/COR1-A, COR1-B, and SOHO/LASCO-C2, illustrating the evolution of the global corona at a heliocentric distance of 2.5 R$_{\odot}$. Panels  (a)-(g) show the reconstructions for CR 2091, and panel (h) shows the reconstruction for CR 2092. Each reconstruction is based on the following set of pB observations:
(a) 27 pB images acquired from 2009 December 6 00:20 UT to December 10 16:05 UT.
(b) 28 pB images acquired from 2009 December 10 02:56 UT to December 14 20:56 UT.
(c) 24 pB images acquired from 2009 December 14 04:05 UT to December 18 16:05 UT.
(d) 29 pB images acquired from 2009 December 18 12:00 UT to December 23 02:56 UT (same reconstruction as that shown in Figure~\ref{fig:mvwc}(c)).
(e) 28 pB images acquired from 2009 December 21 20:00 UT to December 26 20:00 UT.
(f) 26 pB images acquired from 2009 December 26 08:05 UT to December 30 20:00 UT.
(g) 26 pB images acquired from 2009 December 30 08:00 UT to 2010 January 3 23:55 UT.
(h) 28 pB images acquired from 2010 January 2 20:00 UT to January 7 23:55 UT.
The time indicated in each panel represents the midpoint of the corresponding observation interval, while the number in parentheses indicates its duration in days. Panel (d) shows the reconstruction based on observations acquired near the midpoint of CR 2091, whereas panel (h) shows the reconstruction based on observations acquired near the beginning of CR 2092.
\label{fig:mpr}}
\end{figure*}

In this section, we present the results of the 3D electron density reconstruction for CR 2091 using the log-density method applied to multiview pB observations from STEREO/COR1-A, COR1-B, and SOHO/LASCO-C2. Using a 3-fold CV, we determine the optimal regularization parameter to be $\mu_{\rm best}=0.08$. In the multiview $n$-fold CV procedure, 20\% of the data from each vantage point were randomly selected as the validation set for evaluating $\chi$, while the remaining 80\% were used for the reconstruction. All reconstructions presented below were performed with the second-order smoothness constraint and $\mu=0.1$.

Figures~\ref{fig:mvwc}(a) and (b) show the pB image observed by COR1-A at 12:00 UT on 20 December 2009 and the corresponding cross-sectional distribution of the reconstructed 3D electron density in the plane of the sky (POS) passing through the center of the Sun, respectively. Because LASCO-C2 has an effective field of view (FOV) of 2.2--6.1 $R_\odot$ \citep{fra12}, which overlaps with the 1.5--4.0 $R_\odot$ FOV of STEREO/COR1, the reconstruction was performed within the common radial range of 2.2--4.0 $R_\odot$. Figure~\ref{fig:mvwc}(c) shows the reconstructed electron density distribution at a heliocentric distance of 2.5 $R_\odot$, together with the locations of the east and west limbs corresponding to the pB image shown in panel (a). An animation associated with Figure~\ref{fig:mvwc} is available, showing all 29 pB images used in the reconstruction. 

The close agreement between the pB emission and the reconstructed 2D density structures is expected, since the kernel function $K(\rr)$ in the pB integral (Equation~\ref{eq:pb}) reaches its maximum on the POS (or, more generally, on the Thomson sphere) \citep[e.g.][]{fra10}. However, a full 3D density reconstruction is required to determine the spatial distribution of coronal structures and to interpret the streamer configurations observed from different viewing angles. We note that the low-density regions near the poles in Figure~\ref{fig:mvwc}(b) may be artifacts associated with the STEREO/COR1 roll-calibration procedure, which can produce near-zero pB values in coronal holes \citep{fra12}.


A key advantage of the three-view reconstruction is that it reduces the data acquisition period to about 4--5 days, compared with the roughly two weeks required for a single-view reconstruction. This makes it possible to study the temporal evolution of the global coronal structure over the course of a Carrington rotation. Figure~\ref{fig:mpr} shows a series of multiview reconstructions sampled at approximately four-day intervals. The continuous evolution of the global coronal structures throughout CR 2091 is clearly demonstrated by these reconstructions. 

Appendix~\ref{sct:apst} presents the results of single-view tomographic reconstructions obtained using the log-density method from STEREO/COR1-A and COR1-B observations, with each reconstruction centered on the same reference time as the corresponding multiview reconstruction. We find that the substantial overlap (approximately 10 days) between the observation windows of adjacent single-view reconstructions may cause the reconstructed density structures to exhibit artificially smoothed temporal evolution, making relatively rapid coronal changes difficult to resolve. A comparison of the multiview and single-view reconstructions suggests that conventional single-view tomography, which relies on an approximately 14-day observation window and assumes a static corona, may become increasingly unreliable for tracking the evolving global corona when substantial structural changes occur during the observation period. In contrast, the shorter acquisition interval of multiview tomography may provide a more representative description of the evolving global corona.


\subsection{Applications to the Evaluation of Global Coronal Models}
\label{ssc:app}

\begin{figure}[ht!]
\plottwo{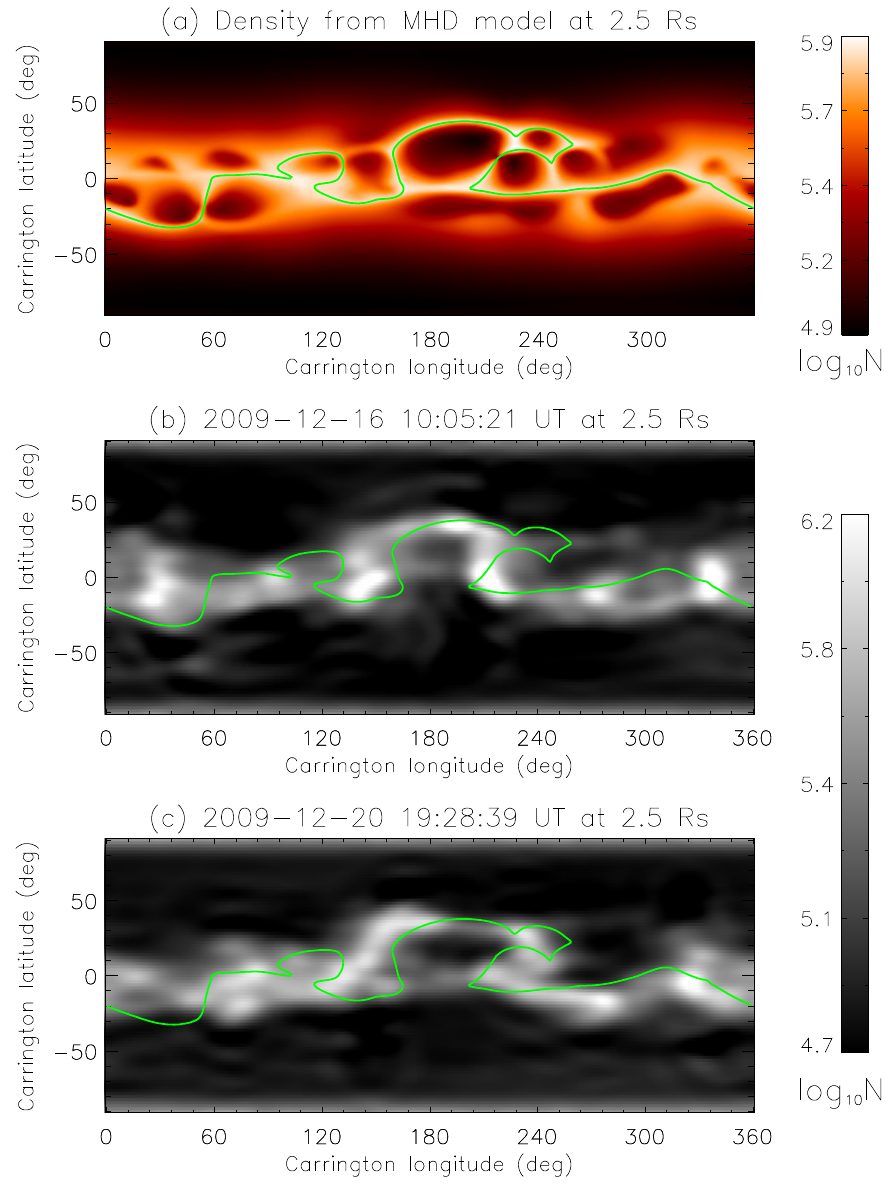}{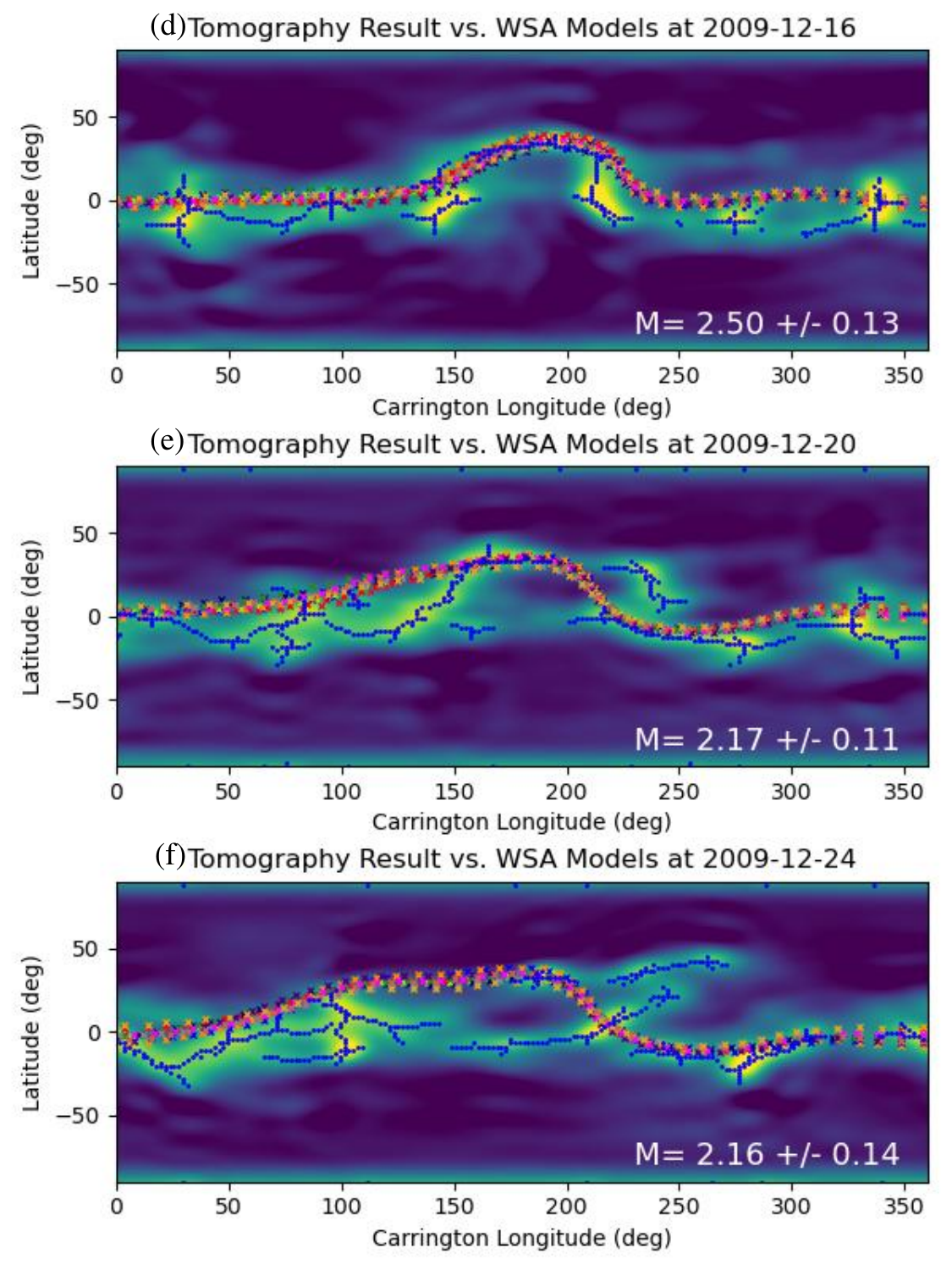}
\caption{Comparison of tomographic electron density reconstructions with the coronal models. (a) Spherical cross-section of the 3D coronal density at a heliocentric distance of 2.5 $R_\odot$, predicted from the thermodynamic MHD simulation for CR 2091 (with the middle time at 2009-12-20 20:34 UT). Panels (b) and (c) show the electron density distributions at 2.5 $R_\odot$ for tomography reconstructions centered on 2009-12-16 10:05:21 UT and 2009-12-20 19:28:39 UT, respectively. The overlaid green contours in panels (a)-(c) represent the magnetic neutral line for the radial component of the magnetic field in the MHD model. Panels (d)-(f) illustrate assessments of the WSA model using the alignment metric method, based on the density distributions at 2.5 $R_\odot$ for tomography reconstructions centered on 2009-12-16, 2009-12-20, and 2009-12-24, respectively. In each panel, blue dots indicate the identified density peaks by scanning the density curve at each latitude and at each longitude. The {\it cross} symbols in different colors represent the magnetic neutral lines for 12 realizations of the WSA model based on ADAPT-GONG input maps on 2009-12-16 12:00:00 UT (d), 2009-12-20 12:00:00 UT (e), and 2009-12-24 12:00:00 UT (f). The calculated alignment metric $M$ is marked on each panel.  
\label{fig:ctm}}
\end{figure}

In this section, we present two examples demonstrating the assessment of global coronal models using multiview electron density reconstructions.

In the first example, we evaluate a global thermodynamic MHD solution for CR 2091 obtained using the Corona Heliosphere (CORHEL) and Magnetohydrodynamics Around a Sphere (MAS) model (referred to as the CORHEL MAS model) developed by Predictive Science Inc. (PSI)\footnote{\url{https://www.predsci.com/stereo/data_access.php}} \citep{mik99,mik07,lion09,riley11}. Figure~\ref{fig:ctm}(a) shows the density distribution at a heliocentric distance of 2.5 $R_\odot$, together with the magnetic neutral line corresponding to the radial component of the magnetic field in the MHD model. This model was obtained from global thermodynamic simulations using Heating Model 1 (the standard heating model described in \citealt{lion09}), with the lower boundary condition specified by the photospheric magnetic field data from SOHO/MDI collected between 05:17 UT on 7 December 2009 and 11:52 UT on 3 January 2010.

A comparison between the simulated density distribution and the tomographically reconstructed electron density using observations acquired near the middle of CR 2091 reveals significant differences between the two (c.f. Figures~\ref{fig:ctm}(a) and (c)). However, the magnetic neutral line in the MHD model, which is expected to correspond to the location of the heliospheric current sheet, is approximately coincident with the regions of peak density in the tomography reconstruction (see Figures~\ref{fig:ctm}(b) and (c)).

In the second example, we evaluate the quality of coronal magnetic field models using the quantitative approach proposed by \citet{jon22}, which is based on the close spatial correspondence between the magnetic neutral line in the magnetic field model and the density enhancements in the tomography reconstruction at a given height (herein referred to as the {\it alignment metric method}). In this method, \citet{jon22} reduce the fixed-radius slice through the tomographic reconstruction to a finite set of significant local density maxima $\{\gamma\}$, and the model magnetic neutral line to  discrete set of points $\{\chi_{NL}\}$.  The alignment metric $M$ is given by:
\begin{equation}
    M = \frac{\overline{P(\chi_{NL})}}{\overline{P(\chi_{shell})}}
    \label{eqn:metric}
\end{equation}
where the denominator is the mean over all points in the spherical shell, the numerator is the mean over the points that make up the neutral line, and the proximity function $P(\chi)$ is defined as:
\begin{equation}
    P(\chi_{i}) = e^{\kappa\,\cos(\min({\theta_{i}}))}
    \label{eqn:proximity}
\end{equation}
where $\kappa$ is a constant and $\min(\theta_{i})$ is the minimum angular separation between $\chi_{i}$ and the nearest electron density peak.

\citet{jon22} applied this approach to assess the large-scale magnetic topology for CR 2098, predicted by the Wang–Sheeley–Arge (WSA) model \citep{wangym92,arge04}. The WSA coronal model combines a PFSS solution from the photosphere to the source surface (typicaly 2.5 $R_\odot$) with a Schatten Current Sheet extension from the source surface to the outer boundary (typically at 5 $R_\odot$). The magnetic field is assumed to be radial at the outer boundary, where an empirical prescription based on magnetic flux-tube expansion and coronal-hole geometry is used to determine the solar-wind speed.

Figures~\ref{fig:ctm}(d)–(f) illustrate the application of the alignment metric technique to the WSA global models constructed from three synoptic maps at 2009-Dec-16 12:00:00 UT, 2009-Dec-20 12:00:00 UT, and 2009-Dec-24 12:00:00 UT, respectively. These times roughly correspond to the middle of the observation periods used for the tomographic reconstructions. The magnetic synoptic maps used in the global models were generated from Global Oscillation Network Group (GONG) magnetograms using the Air Force Data Assimilative Photospheric flux Transport (ADAPT) model \citep{arge10,arge13,hick15}. ADAPT provides ensembles of 12 ``equally probable'' photospheric flux maps for a given time, representing uncertainties in the global surface magnetic field distribution. 

Following the definition of \citet{jon22} (see Equation~\ref{eqn:metric}), the metric $M$ quantifies the spatial alignment between the magnetic neutral line and the density peaks in the tomography reconstruction. We calculate the mean and standard deviation of $M$ over all realizations and obtain values of $2.50\pm0.13$, $2.17\pm0.11$, and $2.16\pm0.14$ for the three dates, respectively. Both visual inspection and quantitative evaluation suggest that the coronal model corresponding to 2009-Dec-16 12:00:00 UT provides the best alignment between the magnetic neutral line and the reconstructed density structures.

\section{Discussion and Conclusions}
\label{sct:dis}
In this study, we developed a log-density tomography technique that enforce positivity of the reconstructed density through a nonlinear mapping and have applied it to the reconstruction of the 3D coronal electron density from white-light pB observations acquired by single-view or multiview coronagraphs. This nonlinear mapping technique has previously been used in differential emission measure inversions and SO/SPICE point-spread-function corrections \citep{plow20,plow23}.  

\citet{vib16} showed that ZDAs in tomographic reconstructions, arising from coronal evolution during the data-acquisition period, can be significantly reduced using time-dependent tomography. This suggests that multiview tomography, with its substantially shorter data-acquisition window, should likewise help alleviate this problem. 

The log-density technique presented in this study provides a more effective solution to this problem. 
Compared with previous approaches, such as the linear method with radially weighted regularization \citep{wan25}, the log-density method enforces strictly positive electron densities and recovers substantially more fine-scale density structures. 
In particular, it produces more compact and sharply defined density structures in both the latitudinal and longitudinal directions than the linear method with radially weighted regularization, while preserving nearly identical globally averaged radial density profiles. This advantage is clearly demonstrated by the analysis of the CR 2098 reconstruction based on STEREO/COR1-B observations.  Nevertheless, the log-density method may still produce artificially low-density features that could be associated with reconstruction artifacts. Such features may arise, at least in part, from temporal evolution of coronal structures during the observation period and uncertainties associated with the STEREO/COR1 roll-calibration procedure.

By leveraging simultaneous observations from STEREO/COR1-A, STEREO/COR1-B, and SOHO/LASCO-C2 during 2009–2010, when the Earth and the two STEREO spacecraft were separated by approximately 60$^{\circ}$, we reconstructed a sequence of 3D coronal electron density distributions for CR 2091 using the newly developed log-density tomography technique. The multiview observations reduced the data-acquisition window to about 4--5 days for each reconstruction, enabling the study of global coronal evolution at a substantially higher temporal cadence than is achievable with conventional single-view tomography. To our knowledge, this represents the first direct observational study of the temporal evolution of the global corona based on a sequence of multiview tomographic density reconstructions. 

Although time-dependent tomography addresses one of the principal limitations of classical rotational tomography by relaxing the assumption of a static corona and enabling the investigation of the temporal evolution of coronal structures \citep[e.g.,][]{but10,vib16,morg21}, it requires additional assumptions regarding the temporal behavior of the density distribution and typically relies on temporal regularization to stabilize the inversion. In contrast, when sufficiently separated multiview observations are available, static multiview tomography can substantially reduce the data-acquisition window while providing independent geometric constraints from different viewing directions. This not only improves the conditioning of the inverse problem and reduces the impact of coronal evolution on the reconstruction, but also avoids introducing model-dependent assumptions about temporal variations in the density. The present study demonstrates that multiview tomography based on coordinated observations from STEREO/COR1-A, STEREO/COR1-B, and SOHO/LASCO-C2 enables reliable reconstructions of the global coronal density over time intervals of only a few days, making it possible to investigate the evolution of large-scale coronal structures throughout a Carrington rotation. Nevertheless, time-dependent tomography remains an important alternative when multiview observations are unavailable or when recovering the temporal evolution itself is the primary scientific objective (e.g., reconstructions of coronal mass ejections in a large FOV, see \citealt{jack11,jaro26}).

We evaluated a static thermodynamic MHD model using our multiview tomographic reconstructions for CR 2091. We found that the modeled density distribution differs appreciably the reconstructed density while the magnetic neutral line in the MAS model agrees reasonably well with the density maxima reconstructed by tomography. The discrepancies between the MHD solution and the tomographic reconstruction are partly attributable to the different representations of the global corona adopted by the two approaches. The thermodynamic MHD model computes a quasi-steady solution corresponding to a synoptic photospheric magnetic map constructed over nearly one Carrington rotation, whereas the multiview tomographic reconstruction is constrained directly by observations acquired within a much shorter interval of approximately 4–5 days. Consequently, the tomographic reconstruction is expected to more closely represent the large-scale coronal density distribution during the selected observing period. In addition, the comparison suggests that the MHD model reproduces the large-scale magnetic topology of the corona more accurately than its plasma properties. This is likely because the plasma density distribution depends not only on the magnetic field configuration but also on the empirical coronal heating and energy transport models adopted in the thermodynamic simulation. A more comprehensive validation of the multiview tomographic reconstruction technique will require comparisons with time-dependent thermodynamic MHD simulations that account for the temporal evolution of the global corona \citep{vib16,lion23,mason23,downs25}. 

Compared with the multiview pB Carrington maps used by \citet{sas19}, multiview tomographic reconstructions provide a more direct and physically meaningful basis for validating global coronal models. Rather than comparing synoptic maps based on pB images with model magnetic features, tomography reconstructs the 3D electron density distribution, which can be compared directly with the density and magnetic structures predicted by thermodynamic MHD models. The reconstructed 3D density volume provides substantially richer spatial information, including the locations, widths, and density contrasts of individual streamer structures, their radial density profiles, and the global coronal density distribution. These quantitative 3D diagnostics offer a complementary means of assessing the spatial structure and density distribution of global coronal models, particularly their magnetic topology and large-scale density structures. Such comparisons complement the more direct approach of comparing observed pB images with synthetic pB images obtained by forward-projecting the model density distributions. While the latter provides a direct test of model predictions against the observations without relying on the additional assumptions involved in tomographic reconstruction, comparisons with the reconstructed 3D density offer further insight into the spatial organization and quantitative properties of coronal structures. Both approaches are therefore valuable and complementary for evaluating global coronal models.

We evaluated a sequence of ADAPT--WSA models for CR 2091 using the alignment metric proposed by \citet{jon22} in conjunction with the multiview tomographic density reconstructions. The best agreement between the magnetic neutral line and the reconstructed density peaks was obtained for 2009 December 16, whereas the alignment deteriorated noticeably for the models corresponding to 2009 December 20 and 2009 December 24. Applying the same metric to CR 2098, \citet{jon22} showed that the emergence of new active regions (ARs) on the far side of the Sun can significantly affect the metric by introducing errors into the global magnetic maps used to drive the coronal models. If new ARs emerge on the far side during the data-acquisition period for a multiview tomographic reconstruction, they cannot be incorporated into the ADAPT-generated synchronic magnetic maps until they rotate onto the Earth-facing disk. Consequently, the magnetic boundary conditions used by the WSA model may no longer accurately represent the global photospheric magnetic field, leading to a degradation of the modeled coronal magnetic configuration. 

A preliminary examination of the NSO synoptic maps\footnote{\url{https://nso.edu/data/nisp-data/synoptic-maps/}} indicates that AR 11037 became visible at the eastern limb on 2009 December 20, while no other numbered active regions were observed to emerge during December 20--24. Located at approximately $L\approx136^{\circ}$ and $B\approx18^{\circ}$ in Carrington coordinates, AR 11037 appears to coincide spatially with the change in the magnetic neutral line evident in Figures~\ref{fig:ctm}(e) and (f). This correspondence supports the possibility that the newly visible far-side active region contributed to the subsequent change in the modeled magnetic neutral line and the degradation of the alignment metric. These results further suggest that incorporating inferred far-side magnetic fields \citep[e.g.,][]{yang24,hein25} or directly observed far-side magnetograms from SO/PHI \citep{yang23} into ADAPT-generated global magnetic maps could substantially improve the accuracy of WSA models and enhance their capability for space-weather forecasting.

Since the presence of active regions on the far side of the Sun is an important consideration when comparing reconstructed 3D coronal densities with global MHD models, selecting periods with relatively weak far-side AR activity may provide more favorable conditions for evaluating MHD models against density reconstructions obtained from either single-view or multiview coronagraph observations. Such comparisons would help assess the consistency between the observed global coronal density structures and those predicted by MHD models under better-constrained magnetic boundary conditions.

In conclusion, we have developed a log-density tomography technique for reconstructing the 3D coronal electron density from single-view and multiview pB observations. The log-density method enforces strictly positive electron densities and recovers finer density structures while maintaining consistency in the global radial density profiles. However, it does not necessarily eliminate all reconstruction artifacts, which may still appear as artificially low-density regions. Applications to multiview observations from STEREO/COR1-A, COR1-B, and SOHO/LASCO-C2 demonstrate that the reconstructed densities provide valuable 3D constraints for evaluating global coronal models. Comparisons with thermodynamic MHD and ADAPT--WSA models highlight the potential of multiview tomography for improving our understanding of the relationship between coronal magnetic fields and plasma structures.

\begin{acknowledgments}
The authors would like to thank Dr. Cooper Downs to provide global thermodynamic MHD models for CR 2091 based on SOHO/MDI data. The work of TW and SIJ has been supported by NASA GSFC through Cooperative Agreement 80NSSC21M0180 to Catholic University of America, Partnership for Heliophysics and Space Environment Research (PHaSER). TW also acknowledges support by NASA grant 80NSSC22K0755. We also thank the anonymous referee for the constructive comments, which have improved the clarity and contents of the paper. This work utilizes data produced collaboratively between Air Force Research Laboratory (AFRL) and the National Solar Observatory. The ADAPT model development is supported by AFRL. The STEREO/SECCHI data used here are produced by an international consortium of the Naval Research Laboratory (USA), Lockheed Martin Solar and Astrophysics Lab (USA), NASA Goddard Space Flight Center (USA), Rutherford Appleton Laboratory (UK), University of Birmingham (UK), Max-Planck-Institut f\"ur Sonnensystemforschung (Germany), Centre Spatiale de Li\`ege (Belgium), Institut d’Optique Th\'eorique et Appliqu\'ee (France), Institut d’Astrophysique Spatiale (France). 
 
\end{acknowledgments}

\begin{contribution}

\end{contribution}

\facilities{STEREO(COR1), SOHO(LASCO/C2), PSI, NSO, GONG}

\software{The code for the log-density reconstruction method is publicly available on GitHub at \url{https://github.com/wang201806/Ne3d_logden}.}

\appendix
\section{3D Tomographic electron density database for Solar Cycle 24 (2007 -- 2014)}
\label{sct:apdd}

\begin{figure*}[ht!]
\begin{interactive}{animation}{mov_fig6.mp4}
\plotone{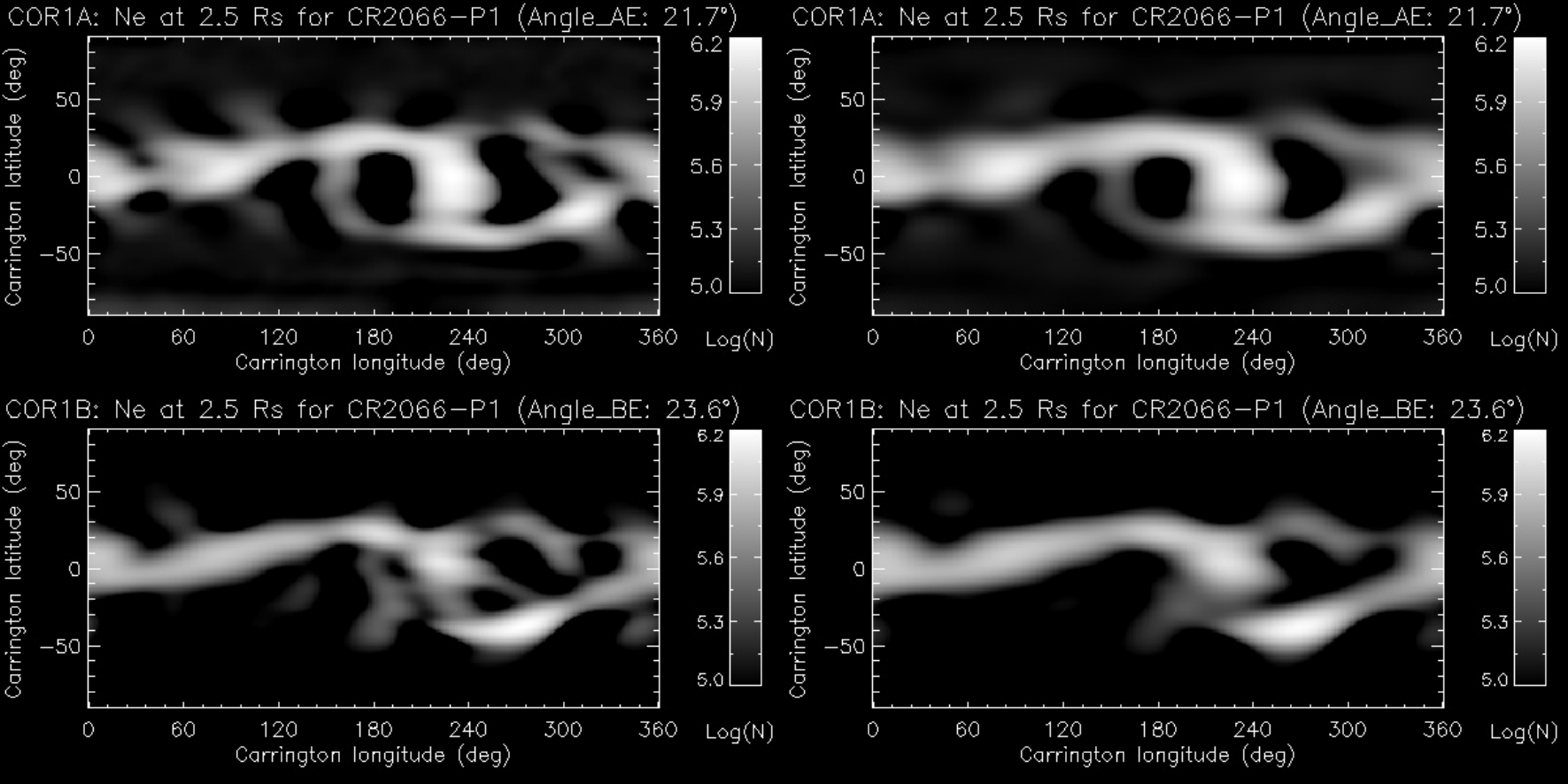}
\end{interactive}
\caption{Demonstration of density reconstructions for CR 2066, obtained using the linear method with radially weighted regularization. Left panels: electron density distributions at a heliocentric distance of 2.5 $R_\odot$, reconstructed from STEREO/COR1-A (Top) and STEREO/COR1-B (Bottom) observations using a regularization parameter of $\mu=1$. Right panels: Same as the left panels, but with $\mu=10$. ``CR 2066-P1 (-P2)" in the plot title indicates that the reconstruction uses observations acquired during the first (second) half of the Carrington rotation. ``Angle\_AE" and ``Angle\_BE" denote the angular separations between COR1-A and Earth and between COR1-B and Earth, respectively. An animation corresponding to this figure shows the electron density distributions at 2.5 $R_\odot$ for 202 reconstructions spanning CRs 2053 -- 2153. The real-time duration of the animation is 16 s.
\label{fig:mvrw}}
\end{figure*}

\begin{figure*}[ht!]
\begin{interactive}{animation}{mov_fig7.mp4}
\plotone{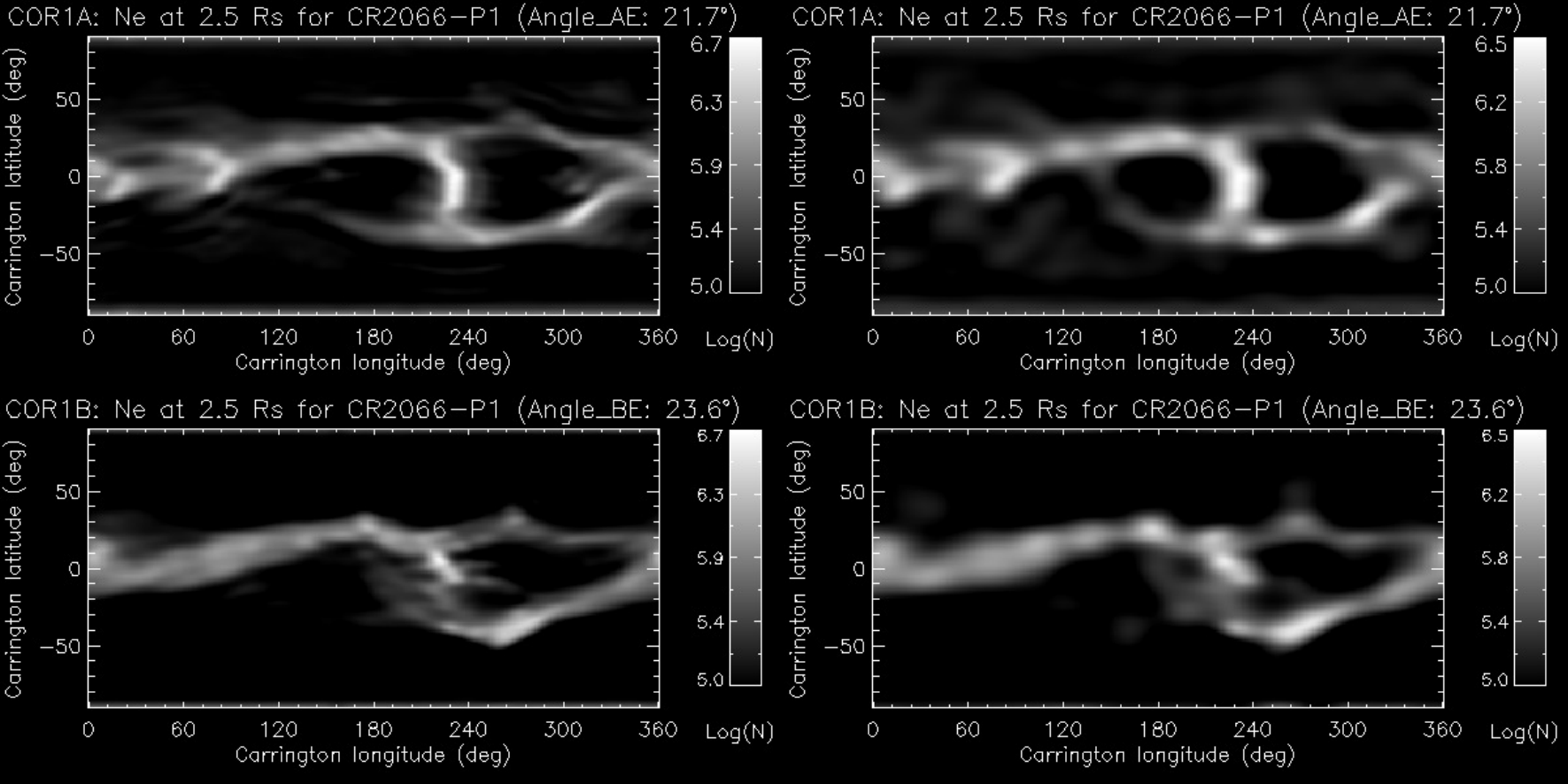}
\end{interactive}
\caption{Demonstration of density reconstructions for CR 2066, obtained using the log-density method. Left panels: electron density distributions at a heliocentric distance of 2.5 $R_\odot$, reconstructed from STEREO/COR1-A (Top) and STEREO/COR1-B (Bottom) observations using a regularization parameter of $\mu=0.05$. Right panels: Same as the left panels, but with $\mu=0.5$. An animation corresponding to this figure shows the electron density distributions at 2.5 $R_\odot$ for 202 reconstructions spanning CRs 2053 -- 2153. The real-time duration of the animation is 16 s.
\label{fig:mvps}}
\end{figure*}

Using the linear tomographic technique with radially weighted regularization, we have constructed databases of 3D electron density reconstructions from STEREO/COR1-A and COR1-B pB observations, respectively. The COR1-A database includes CRs 2053--2153, covering the period from 2007 February 8 to 2014 August 18, whereas the COR1-B database includes CRs 2052 to 2154, covering the period from 2007 January 8 to  2014 September 17 \citep{wan25}. Two reconstructions were generated for each Carrington rotation, corresponding to observations acquired during its first and second halves, respectively. The inversions were performed using FORTRAN-90 code on a spherical grid of $361\times181\times51$ points in longitude, latitude, and radius  within a domain of $1.5 \le r \le 4.0,R_\odot$. Cross-validation tests indicate an optimal regularization parameter of $\mu_{\rm best}\approx0.1$. However, to suppress negative-density values (which are set to zero) and other reconstruction artifacts, we provide two solutions with larger regularization parameters, $\mu=1$ and 10, for each reconstruction rather than the $\mu_{\rm best}$ solution. Figure~\ref{fig:mvrw} shows an example of electron density reconstructions for CR 2066 from COR1-A and COR1-B observations. An animation showing the reconstructed densities for CRs 2053--2153 is available. The reconstructed density datasets, provided in standard FITS format, together with the inversion code, are publicly available on \href{https://stereo-ssc.nascom.nasa.gov/data/ins_data/secchi/cor1_tomography_data.shtml}{the SSC webpage}. 

In this study, all electron density reconstructions previously obtained using the linear method with radially weighted regularization are regenerated using the newly developed log-density method, based on the same forward model matrix $\avec$ and corresponding data vector $\yy$ used for each original reconstruction. Cross-validation tests indicate an optimal regularization parameter of $\mu_{\rm best}\approx0.04$. We provide two solutions with $\mu=0.05$ and 0.5, for each reconstruction. Figure~\ref{fig:mvps} shows an example of electron density reconstructions for CR 2066 from COR1-A and COR1-B observations. An animation showing the reconstructed densities for CRs 2053--2153 is available. The datasets of log-density density reconstructions, together with the inversion code, are publicly available\footnote{\url{https://stereo-ssc.nascom.nasa.gov/DEV/cor1_tomography_data.shtml}}.

\section{The log-density method with radially-weighted regularization}   
\label{sct:aprw}
Radially-weighted regularization can also be applied to the log-density method. To investigate whether this regularization improves tomographic reconstructions obtained with the log-density method, as it does with the linear method, we first derive the corresponding linear system for $\sv$, in which the regularization matrix $\rvec$ is applied to $\xx(\sv)$, i.e.,
\begin{equation}
	\min_{\mathrm{s}}  F=\norm{\avec\xx(\vec{s})-\yy}^2+\mu\norm{\rvec\xx(\sv)}^2.
	\label{eq:rwx}
\end{equation}
Setting $\pder{F}{\sv}=0$ yields a nonlinear equation
\begin{equation}
\left[\dg(\xx^{\prime}(\sv))\avec^T\avec + \mu\,\dg(\xx^{\prime}(\sv))\rvec^T\rvec\right]\xx(\sv) = \dg(\xx^{\prime}(\sv))\avec^T\yy,
\label{eq:pfx}
\end{equation}

Expanding $\xx(\sv)$ to the first order about a reference value $\sv_0$, $\xx(\sv)\approx\xx(\sv_0)+\dg(\xx^{\prime}(\sv_0))(\sv-\sv_0)$, Equation (\ref{eq:pfx}) can be recast as the following linear system for $\sv$
\begin{equation}
    \mvec\,\sv = \vec{b}, 
    \label{eq:mxb}
\end{equation}
where 
\begin{eqnarray}
  \mvec &=& \dg(\xx^{\prime}(\sv_0))(\avec^T\avec+\mu\,\rvec^T\rvec)\,\dg(\xx^{\prime}(\sv_0)), \label{eq:dfmx} \\  
  \vec{b} &=& \dg(\xx^{\prime}(\sv_0))\avec^T\left[\yy-\avec\left(\xx(\sv_0)-\dg(\xx^{\prime}(\sv_0))\sv_0\right)\right]\\ 
  &\quad &-\mu\,\dg(\xx^{\prime}  (\sv_0))\rvec^T\rvec\left(\xx(\sv_0)-\dg(\xx^{\prime}(\sv_0))\sv_0\right).  \notag \label{eq:dfbx}
\end{eqnarray}

To compare the two methods under radial weighting, we apply the same regularization matrix $\rvec_w$ used in the linear method \citep{wan25} to the log-density method. Here, $\rvec_w$ represents second-order smoothness regularization with a radial weighting factor of $w = 1/N_{\rm bg}(r)$.

\begin{figure*}[ht!]
\plotone{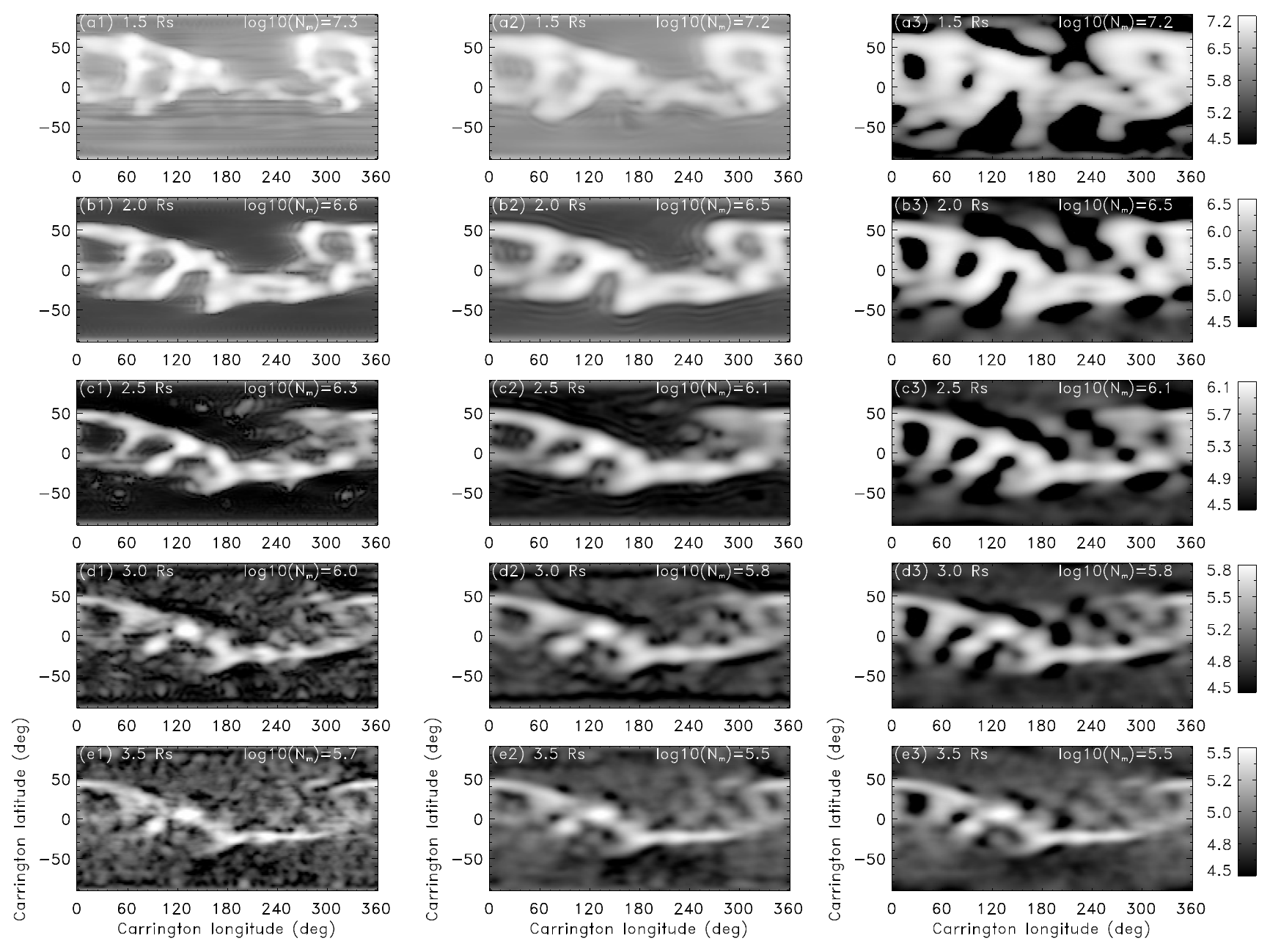}
\caption{ 
Distributions of the 3D electron density for CR 2098 at heliocentric distances of 1.5, 2.0, 2.5, 3.0, and 3.5 $R_\odot$, reconstructed from STEREO/COR1-B observations.
The left panels show the results obtained using the log-density method with radially-weighted regularization and the optimal regularization parameter $\mu_{\rm best} = 0.027$. The middle panels show the results obtained using the same method as in the left panels but with $\mu = 0.3$. The right panels show the results obtained using the linear method with radially-weighted regularization and the optimal regularization parameter $\mu_{\rm best} = 0.3$ (same as the right panels of Figure~\ref{fig:pcmap}).
\label{fig:lgrw}}
\end{figure*}

\begin{figure*}[ht!]
\plotone{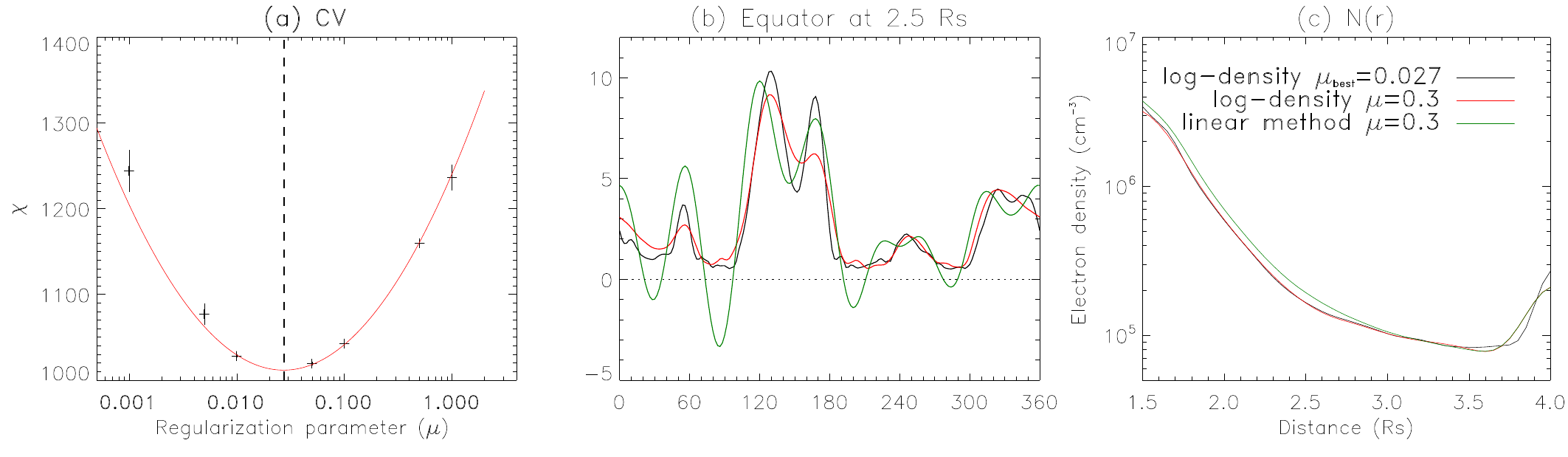}
\caption{
(a) Determination of the optimal regularization parameter using cross-validation for the CR 2098 density reconstruction obtained using the log-density method with radially weighted regularization. The data points represent the $\chi$ values of the solutions obtained for different values of $\mu$, and the red curve shows a parabolic fit. The vertical dashed line indicates the resulting optimal value, $\mu_{\rm best}=0.027$. (b) Comparison of the density profiles along the equator at 2.5 $R_\odot$ for three reconstructions: the log-density method with $\mu_{\rm best}=0.027$ (black) and $\mu=0.3$ (red), and the linear method with $\mu=0.3$ (green). Both methods use radially weighted regularization. (c) Radial profiles of the globally averaged electron density for the same three reconstructions. For the linear-method reconstruction, the radial density profile is calculated by averaging only the positive density values.
\label{fig:lgprf}}
\end{figure*}

Figure~\ref{fig:lgrw} compares the 3D electron density distributions for CR 2098 reconstructed from STEREO/COR1-B observations using the log-density method (panels (a2)–(e2)) and the linear method (panels (a3)–(e3)), both with radially weighted regularization and the same regularization parameter, $\mu=0.3$. The two methods yield broadly consistent density structures, including their overall shapes, morphological features, and maximum density values at different heliocentric heights. However, the log-density method effectively suppresses the longitudinal oscillatory artifacts that are clearly visible in the linear-method reconstruction at latitudes between $-90^\circ$ and $-50^\circ$ (see panels (a3)–(c3) and Section~\ref{ssc:cpr}).

Note that, because the solutions $\xx(\mu)$ of Equation~(\ref{eq:min}) and $\xx_s(\mu)$ of Equation~(\ref{eq:rwx}) are different, with $\xx_s=e^{\sv}$, the dependence of $\chi$ on $\mu$ also differs between the linear and log-density methods. Figure~\ref{fig:lgprf}(a) illustrates the 3-fold cross-validation used to determine the optimal regularization parameter for the log-density method with radially weighted regularization, yielding $\mu_{\rm best}=0.027$. Figures~\ref{fig:lgrw}(a1)–(e1) show the density distributions at different heliocentric heights reconstructed using this method with $\mu_{\rm best}=0.027$. Figures~\ref{fig:lgprf}(b) and (c) compare the equatorial density profiles at 2.5 $R_\odot$ and the globally averaged radial density profiles, respectively, for three reconstructions obtained using the linear and log-density methods with radially weighted regularization. The comparison shows that the log-density method with radially weighted regularization and $\mu_{\rm best}=0.027$ recovers the sharpest density structures.

In addition, the reconstruction obtained using the log-density method without radial weighting in the regularization (Figures~\ref{fig:pcmap}(a2)–(e2)) agrees well with that obtained using the same method with radially weighted regularization (Figures~\ref{fig:lgrw}(a1)–(e1)). This similarity can be explained by the fact that the smoothness regularization based on $\rvec\sv$, which involves derivatives of the logarithmic density, implicitly incorporates a density normalization through the first-order derivative
\begin{equation}
\frac{\partial\,{\rm ln}\xx}{\partial u}
=\frac{1}{\xx}\frac{\partial\xx}{\partial u}, \quad (u =\phi,  \theta, {\rm or}\, r),
\label{eq:nrm}
\end{equation}
and the second-order derivative is obtained by differentiating this normalized first-order derivative. Consequently, the log-density formulation already accounts for variations in the local density scale in the smoothness regularization. This may help explain why explicitly introducing radial weighting has a relatively small additional effect on the reconstruction.

\section{Temporal Evolution of 3D Coronal Density Distributions from a Single Viewpoint}   
\label{sct:apst}

\begin{figure*}[ht!]
\plotone{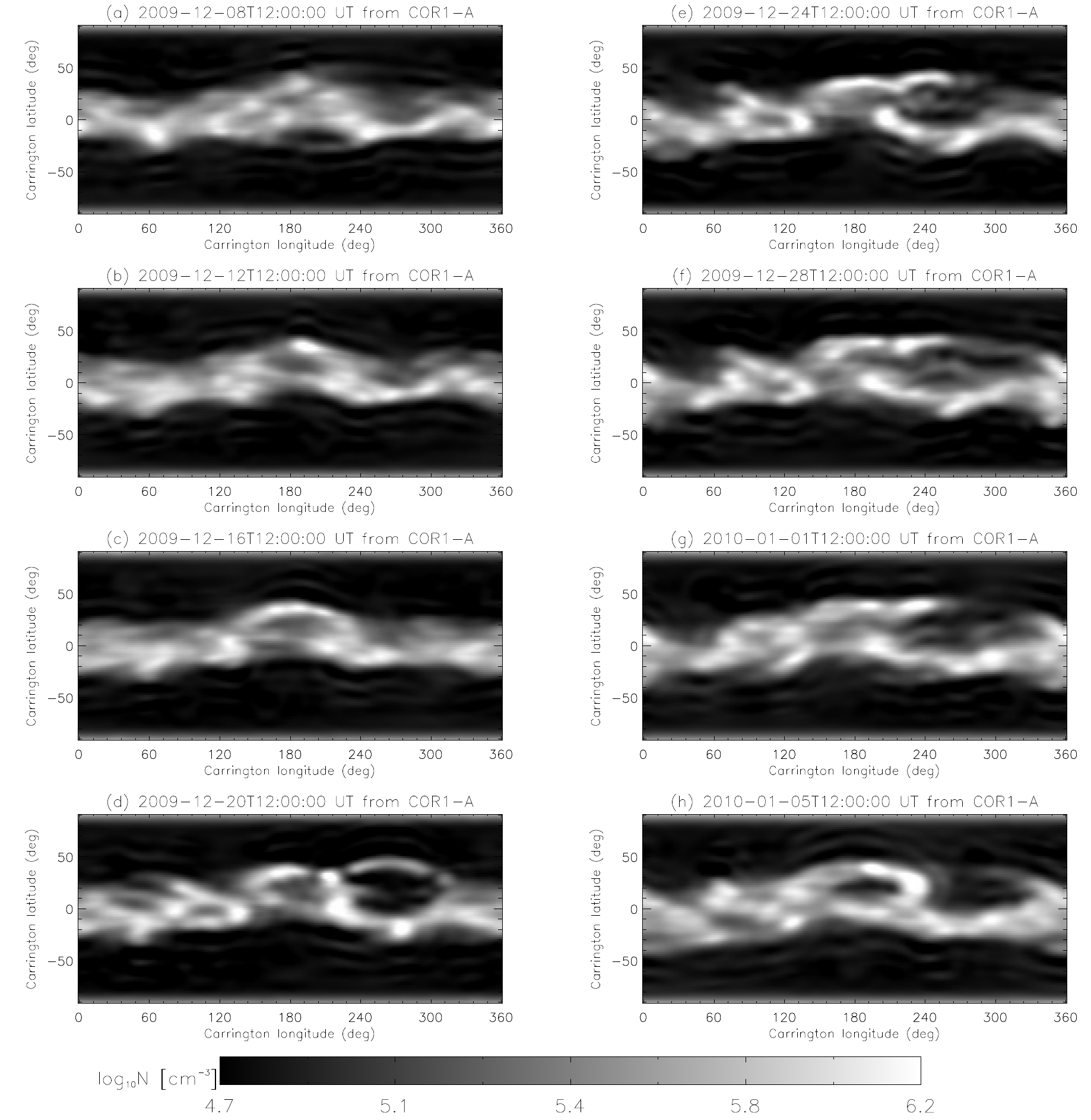}
\caption{
Electron density distributions at a heliocentric distance of 2.5 $R_{\odot}$ for CR 2091 (panels (a)–(g)) and CR 2092 (panel (h)), sampled at approximately four-day intervals. Each reconstruction is obtained using the log-density method from STEREO/COR1-A pB observations acquired over a 14-day interval. The observation intervals are centered at (a) 2009 December 8 12:00 UT, (b) 2009 December 12 12:00 UT, (c) 2009 December 16 12:00 UT, (d) 2009 December 20 12:00 UT, (e) 2009 December 24 12:00 UT, (f) 2009 December 28 12:00 UT, (g) 2010 January 1 12:00 UT, and (h) 2010 January 5 12:00 UT. 
\label{fig:spra}}
\end{figure*}

\begin{figure*}[ht!]
\plotone{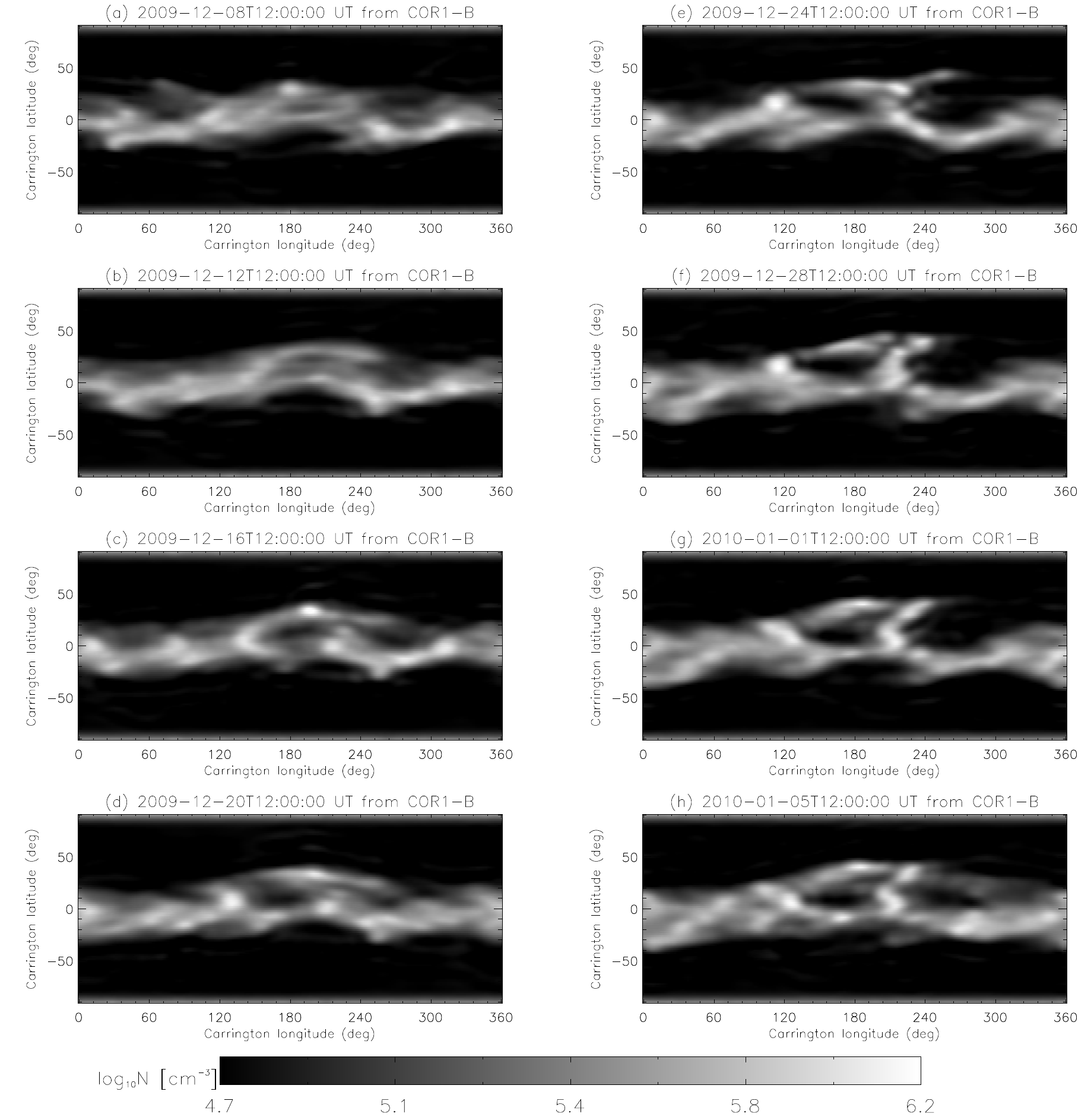}
\caption{
Same as Figure~\ref{fig:spra}, but showing electron density reconstructions from STEREO/COR1-B observations.
\label{fig:sprb}}
\end{figure*}

To examine the impact of the observation duration on the reconstruction of evolving coronal structures, we performed a series of single-view tomographic reconstructions using the log-density method from STEREO/COR1-A  and COR1-B observations. Comparison of these results with the multiview reconstructions allows us to assess how the shorter acquisition interval affects the recovery and temporal evolution of large-scale coronal density structures.  

Eight reconstructions were obtained at 4-day intervals, each using pB images acquired over an approximately 14-day period centered on the corresponding reference time. Although this sliding-window approach provides a sequence of reconstructions with a nominal four-day sampling interval, adjacent reconstructions share a substantial fraction of their input observations.
Consequently, temporal variations in the corona are likely to be smoothed out in the reconstructed density distributions, making relatively rapid coronal evolution more difficult to resolve. This effect is evident in the more gradual changes in the central coronal structures at longitudes between $120^{\circ}$ and $240^{\circ}$ across the COR1-B reconstructions (Figure~\ref{fig:sprb}(e)–(h)).

Comparison between the density distributions reconstructed independently from STEREO/COR1-A and COR1-B observations (see Figures\ref{fig:spra} and~\ref{fig:sprb}) show relatively consistent large-scale density structures during the earlier period (panels (a)–(c)), while substantial differences in their morphology and spatial distributions become apparent in the later reconstructions (panels (d)-(h)). This discrepancy may partly reflect the evolution of large-scale coronal structures during the approximately 14-day observation intervals, which challenges the quasi-static assumption underlying conventional single-view tomography. In particular, temporal variations in the corona may be mapped into apparent spatial differences in the reconstructed density distributions when observations acquired over an extended period are combined under a static-corona assumption. 

The multiview reconstructions (see Figure~\ref{fig:mpr}), which are based on a substantially shorter observation interval of approximately 4–5 days, also reveal distinct density structures during this period (c.f. panels (d)-(h)). These results suggest that the shorter acquisition interval of multiview tomography may provide a more representative description of the evolving global corona and improve our ability to follow changes in its large-scale density structures.

\bibliography{wang}{}
\bibliographystyle{aasjournalv7}

\end{document}